\pdfoutput=1
\documentclass[11pt]{article}

\usepackage[margin=1in]{geometry}
\usepackage{amsmath,amssymb}
\usepackage{graphicx}
\usepackage{dcolumn}
\usepackage{bm}
\usepackage{booktabs}
\usepackage[numbers,sort&compress]{natbib}
\usepackage{authblk}
\usepackage[hidelinks]{hyperref}

\title{Spatiotemporal Reconstruction of Ocean Wave Fields\\
from Sparse Measurement Probes}

\author[1,2]{Lars ten Hacken}
\author[1]{Fazlolah Mohaghegh}
\author[1]{Reza Alam\thanks{Corresponding author. Email: \href{mailto:reza.alam@berkeley.edu}{reza.alam@berkeley.edu}}}
\affil[1]{University of California, Berkeley, 94720, CA, USA}
\affil[2]{Eindhoven University of Technology, Groene Loper 3, 5612 AE, The Netherlands}
\date{}

\begin{document}

\maketitle

\begin{abstract}
Phase-resolved reconstruction estimates ocean wave fields from sparse local measurements. We couple Linear Wave Theory with a corrected dispersion relation (LWT--CDR) to a stochastic Ensemble Kalman Filter (EnKF) with covariance localization, adaptive inflation, and spectral filtering. Nonlinear HOS-Ocean simulations provide synthetic references for unidirectional JONSWAP seas with $T_p=8\,\mathrm{s}$ and steepness $\varepsilon=0.025$--$0.10$. We examine probe number, spacing, motion, measurement noise, assimilation interval, and open boundaries. With four probes over $10\lambda_p$, assimilated every $T_p/16$, late-time RMSE normalized by empirical $H_s$ is $0.0750\pm0.0035$ at $\varepsilon=0.10$ in the periodic domain (mean and population standard deviation over 18 realizations). A separate open-boundary synthetic test gives $0.0640\pm0.0032$ under different noise and boundary conditions. CDR reduces the high-steepness error by $25.9\%$ and $32.1\%$, respectively, relative to uncorrected linear propagation. Counter-wave probes remain close to fixed-probe performance, whereas co-moving probes near peak group velocity degrade most. Single-thread reconstruction runs approximately $309\times$ and $156\times$ faster than real time, respectively. These results show that a linear model with corrected dispersion provides a favorable accuracy - efficiency trade-off for phase-resolved reconstruction under the tested synthetic conditions; independent future forecast skill and field validation remain to be demonstrated.
\end{abstract}


\section{Introduction}

Phase-resolved reconstruction of an ocean surface means recovering the full elevation field $\eta(x,t)$, including individual crests and troughs, from a finite number $P$ of measurements. It differs from statistical wave forecasting, which returns spectral information such as $H_s$ and $T_p$ without resolving the phase of individual waves. It also differs from interpolation, which assumes the measurements are dense enough that the surface between them follows from smooth fitting. The difficult case is sparse reconstruction: $P\sim O(1)$ probes are used to estimate a wave field that requires $N=10^2$ to $10^3$ grid points to resolve. In this setting, individual crests cannot be resolved by spatial sampling alone, and must be inferred jointly from the sparse measurements and a dynamical model. The problem becomes tractable because ocean waves obey known wave dynamics, allowing temporal propagation to supply information that is missing from any single snapshot.

This problem matters operationally in applications that benefit from knowing the incoming wave field before it reaches the structure or vessel. These include: (i) wave-energy converters, whose power take-off can approach optimal absorption when tuned to the incident elevation one to two peak periods ahead \cite{fusco2010short,ringwood2014energy}; (ii) surface vessels, which can reduce roll resonance, slamming, and cargo-transfer failures by anticipating individual large waves \cite{belmont2014examination,connell2015development}; and (iii) offshore infrastructure, where short-term rogue-wave warning can reduce operational risk \cite{janssen2009extension,breunung2024prediction}. In all these cases, the useful quantity is not merely the wave elevation at one point, but a phase-resolved estimate of the surrounding surface over a sufficiently dense spatial grid.

A likely path toward such measurements is the increasing use of unmanned surface vehicles (USVs) as mobile ocean-sensing platforms. Existing buoy networks provide valuable in-situ data, but they remain spatially sparse, with global networks operating roughly $1{,}250$ drifting buoys and $400$ moored buoys, leaving large gaps in many regions \cite{DataBuoyCooperationPanel2024}. USVs complement these networks by carrying sensors into regions where fixed buoys cannot operate persistently, such as severe weather, polar zones, and fast-changing fronts, and by providing on-demand observations at the local spatial scales relevant to phase-resolved reconstruction \cite{Patterson2025UncrewedInterface}. Even on such platforms, the measurements remain spatially sparse relative to the grid needed to resolve the full wave shape, so direct interpolation is insufficient. A fast physics-based reconstruction method is therefore needed to convert a small number of local probe measurements into a dynamically consistent surface estimate that can support downstream prediction, control, and operational planning.

The need for such a method places the present problem between two limits: dense-measurement reconstruction, where the wave field is strongly constrained by the data, and fully nonlinear prediction, where the physics is rich but computational cost is high. Existing approaches can be organized into four complementary directions: (1) variational and optimization-based reconstruction, (2) sequential data assimilation, (3) direct physics-based reconstruction and deterministic prediction, and (4) machine-learning-based methods. The boundaries between these categories are not rigid, as several studies combine elements of more than one approach.

First, variational and optimization-based methods minimize the misfit between simulated and measured elevations, often using a Higher-Order Spectral (HOS) forward model \cite{Dommermuth1987AWaves,West1987AHydrodynamics,Ducrozet2016HOSOcean}. Such methods have been demonstrated for sparse wave gauges \cite{Desmars2020ExperimentalGauges} and randomly distributed measurements \cite{Desmars2021ReconstructionMethod}. Related optimization approaches retain nonlinear HOS physics while solving for a field or modal representation from observations \cite{Desmars2020ExperimentalGauges,Desmars2021ReconstructionMethod,Desmars2023NonlinearWaves}. Adjoint formulations use gradients computed through an adjoint equation to handle high-dimensional control spaces \cite{Wu2022AnMethod}, while ensemble-based variational schemes have also been considered for nonlinear deep-water waves \cite{Fujimoto2023Ensemble4DVar}. The strength is nonlinear fidelity; the cost is repeated forward and/or adjoint solves over each measurement window.

Second, sequential data assimilation merges each new measurement into a running estimate through a Bayesian update rather than solving a batch inverse problem. The classical Kalman filter has been applied to reconstruction from discrete wave-height sensors, including numerical and wave-tank demonstrations \cite{Chen2023AFields}, but full covariance storage and matrix operations become expensive for spatially extended wave fields. The Ensemble Kalman Filter (EnKF) \cite{Burgers1998AnalysisFilter,Evensen2003TheImplementation} reduces this burden by representing the covariance with an $N_e$-member Monte Carlo ensemble. EnKF--HOS has been tested with sparse point observations in synthetic cases as well as with spatially distributed radar measurements \cite{Wang2021PhaseResolvedAssimilation}, although the nonlinear HOS forecast remains computationally demanding. Related assimilation studies have jointly estimated waves and currents \cite{Wang2022WavesCurrents}. More recently, nonlinear phase-resolved wave simulations have coupled a pseudospectral wave model directly with an EnKF \cite{Wang2025NonlinearEnKF}. Real-time phase-resolved wave-field reconstruction has also been demonstrated using ensemble-transform filtering with linear wave dynamics \cite{Wang2025ETKF}.

Third, direct physics-based methods infer wave fields from measured profiles and propagate them using reduced-order wave dynamics or deterministic reconstruction. Examples include wave-physics-based sparse-to-dense estimation designed for real-time execution \cite{Bergamasco2021}, predictable-zone analyses for fixed and moving probes \cite{Qi2018}, and rapid deterministic prediction from sparse field buoy arrays \cite{Fisher2021SparseBuoys}. Reduced-cost Lagrangian formulations have also been evaluated in directional seas, including experimental validation and second-order extensions \cite{Kim2023DirectionalRealtime,Kim2024LagrangianWave}. The effect of wave-model complexity on irregular-wave simulation accuracy has likewise been quantified \cite{Lunser2022ModelComplexity}.

Fourth, machine-learning methods include phase-resolved reconstruction from sparse remote-sensing data and physics-informed data assimilation \cite{Ehlers2023MachineData,Ehlers2025PhysicsInformedWaves}, rapid prediction of nonlinear dispersive waves \cite{Mohaghegh2021RapidWave}, and phase-resolved field prediction with varying buoy positions \cite{Chen2024VaryingBuoys}. More broadly, physics-constrained neural networks have reconstructed unsteady flow fields from sparse, noisy measurements \cite{Mo2025SparseNoisy}.

The present work focuses on a narrower operating point within this literature: sequential reconstruction from only $P\sim O(1)$ local in-situ probes using a deliberately reduced-fidelity forecast model whose per-cycle cost is compatible with single-CPU real-time execution. The specific contribution is the systematic evaluation of Linear Wave Theory with a corrected dispersion relation (LWT--CDR) embedded in a stochastic EnKF, including innovation-driven inflation, sensitivity tests of probe count, spacing, cadence, noise, and motion, and explicit single-thread timing benchmarks. The question addressed here is whether this speed--fidelity trade-off remains useful across the tested one-dimensional JONSWAP sea states.

This work develops and evaluates that combination. The forecast model uses LWT--CDR to approximate the phase-speed effect of Stokes-drift advection \cite{Desmars2020ExperimentalGauges}; the assimilation is a stochastic EnKF with covariance localization and innovation-driven additive inflation. Reference fields are generated using HOS-Ocean \cite{Ducrozet2016HOSOcean} from JONSWAP-sampled initial conditions \cite{Hasselmann1973MeasurementsJONSWAP}, spanning $\varepsilon\in[0.025,0.10]$ at fixed $T_p=8\,\mathrm{s}$. A systematic sensitivity analysis covers measurement noise, probe count, assimilation interval, and probe geometry, including non-uniform spacing and probe motion. With $4$ probes per $10\lambda_p$ and assimilation at $T_p/16$, the method reaches normalized late-time $\mathrm{RMSE}=0.0750\pm0.0035$ at $\varepsilon=0.10$ in the periodic domain (mean and population standard deviation over 18 evaluation realizations). A separate open-boundary test with absorption and generation zones gives late-time normalized RMSE $=0.0640\pm0.0032$ at $\varepsilon=0.10$ under its own measurement-noise and boundary configuration. Single-thread benchmarks of the implementation achieve approximately $309\times$ real-time speed in the periodic domain and $156\times$ in the open domain. The probe-motion experiments show a non-monotonic dependence on co-moving speed: counter-wave probes remain close to fixed-probe performance, while the strongest degradation occurs for co-moving probes near the peak group velocity. In the tested mixed-direction cases at $|v_p|=c_{g,p}$, one counter-wave probe was sufficient to maintain meaningful reconstruction accuracy.

\label{theory}

\section{Mathematical formulation}
\subsection{Problem Setup and Notation}

Our goal is to reconstruct the full wave surface $\eta(x,t)$ at $N$ spatial grid points (with $N=\mathcal{O}(100\text{-}1000)$) from sparse measurements at $P=\mathcal{O}(1)\ll N$ probe locations, over a time horizon $t\in[0,T]$. Throughout this work we assume a one-dimensional, unidirectional, deep-water sea state ($k_n h \gg 1$, where $h$ is the water depth), discretized on a uniform spatial grid $x_n=(n-1)\Delta x$ with $\Delta x=L/N$ and the corresponding standard FFT wavenumber grid $k_n=2\pi(n-1)/L$ for $n\le N/2$ and $k_n=2\pi(n-1-N)/L$ for $n>N/2$.

We define $\mathbf{x}^*(t)$ as the state vector of size $N\times 1$, namely the wave elevation at all grid points at time $t$,
\begin{equation}
\mathbf{x}^*(t) = [\eta_1(t),\eta_2(t),\ldots,\eta_N(t)]^\top \in \mathbb{R}^N,
\end{equation}
where $\eta_n(t)$ is the wave surface elevation at grid point $n$. Note that $\mathbf{x}^*(t)$ is the true water surface, which is not known to us. Our goal is to find the best possible estimate of $\mathbf{x}^*(t)$ from observations combined with a model.

We also define $\mathbf{y}(t)$ as the observation vector of size $P\times 1$, the measured elevations at probes,
\begin{equation}
\mathbf{y}(t) = [y_1(t),y_2(t),\ldots,y_P(t)]^\top \in \mathbb{R}^P,
\end{equation}
where $y_j(t)=\eta(x_j^{\text{probe}},t)+\nu_j$ is the noisy measurement at probe $j$, with $\nu_j\sim\mathcal{N}(0,\sigma_m^2)$. Here $\mathcal{N}(0,\sigma_m^2)$ denotes a Gaussian distribution with mean $0$ and variance $\sigma_m^2$, and the symbol $\sim$ means ``is drawn from''.

Since we do not know the actual solution $\mathbf{x}^*(t)$, we start with a guess. In the EnKF, we start with a group of $N_e=\mathcal{O}(100)$ guesses, and we call this collection our ensemble $\mathbf{X}(t)$:
\begin{equation}
\mathbf{X}(t) = \left[\mathbf{x}^{(1)}(t),\mathbf{x}^{(2)}(t),\ldots,\mathbf{x}^{(N_e)}(t)\right] \in \mathbb{R}^{N\times N_e}.
\end{equation}
Each $\mathbf{x}^{(i)}(t)$ is a candidate guess of the unknown true wave field $\mathbf{x}^*(t)$, and we maintain $N_e$ such guesses simultaneously.

\subsection{Ensemble Kalman Filter: Overview}

The EnKF cycles between two steps:
\begin{enumerate}
\item \textbf{Forecast:} Propagate the prior ensemble $\mathbf{X}(t)$ forward using the analytical wave model,
\begin{equation}
\mathbf{x}^{(i)}(t)\xrightarrow{F}\mathbf{x}^{(i)}(t+\Delta t),\quad i=1,\ldots,N_e.
\end{equation}
\item \textbf{Analysis:} Update the ensemble using new measurements.
\end{enumerate}

At $t=0$, each ensemble member is initialized as random noise,
\begin{equation}
\mathbf{x}^{(i)}(0)\sim\mathcal{N}(\mathbf{0},\sigma_{\text{initial}}^2\mathbf{I}),\quad i=1,\ldots,N_e.
\end{equation}
The initial spread $\sigma_{\text{initial}}$ is a tuning parameter. If $\sigma_{\text{initial}}$ is too large, convergence is slow; if too small, the ensemble members become too similar and uncertainty is underestimated. For a typical ocean wave spectrum, the surface elevation has standard deviation $\sigma_\eta\approx H_s/4$. Initial perturbations of $10\text{-}20\%$ of this value are reasonable; we adopt $20\%$ (i.e., $\sigma_{\text{initial}}=0.2\times H_s/4=H_s/20$) throughout. A comparison against a smaller initial spread showed negligible late-time differences. We note that a more informed prior could be constructed by sampling Fourier amplitudes from the JONSWAP spectrum directly; the white-noise prior used here is deliberately uninformative, demonstrating that the method can reconstruct the wave field without an initial-state estimate.

\subsection{Forecast Step}

At each forecast step, each ensemble member is propagated forward using the forecast operator $F$, based on Linear Wave Theory (LWT):
\begin{equation}
\mathbf{x}^{(i)}(t+\Delta t) = F\left[\mathbf{x}^{(i)}(t)\right].
\end{equation}
In physical space, calculating wave propagation is a convolution (computationally expensive), whereas in Fourier space it becomes an element-wise multiplication (computationally cheap). We therefore evolve the wave field in Fourier space, where each mode $n$ with wavenumber $k_n$ travels at its own phase speed.

We adopt the Fourier convention $\eta(x,t)=\sum_n\hat{\eta}_n(t)e^{ik_nx}$ with signed angular frequencies $\omega_n=\text{sign}(k_n)\sqrt{g\lvert k_n\rvert}$, so that the time-evolution factor in Fourier space is
\begin{equation}
\hat{\eta}_n(t+\Delta t) = \hat{\eta}_n(t)\,e^{-i\omega_n\Delta t},
\end{equation}
which corresponds to phase velocity $c_n=\omega_n/k_n=\sqrt{g/\lvert k_n\rvert}$ for $k_n\neq0$. With this convention, the conjugate pair at $\pm k_n$ represents a real wave propagating in the $+x$ direction; the negative-wavenumber coefficient is required by Hermitian symmetry rather than representing an independent counter-propagating wave. Equivalently, dropping the superscript $(i)$ for simplicity,
\begin{equation}
\hat{\mathbf{x}}=\mathcal{F}(\mathbf{x}),\qquad \hat{\mathbf{x}}_{\text{new}}=\hat{\mathbf{x}}\odot e^{-i\boldsymbol{\omega}\Delta t},\qquad \mathbf{x}_{\text{new}}=\mathcal{F}^{-1}(\hat{\mathbf{x}}_{\text{new}}),
\end{equation}
where $\odot$ denotes the element-wise (Hadamard) product and $\boldsymbol{\omega}=[\omega_1,\ldots,\omega_N]^\top$. Combined,
\begin{equation}
\mathbf{x}(t+\Delta t)=F[\mathbf{x}(t)]=\mathcal{F}^{-1}\left[\mathcal{F}(\mathbf{x})\odot e^{-i\boldsymbol{\omega}\Delta t}\right].
\end{equation}
Since $\eta$ is real, $\hat{\eta}_n$ satisfies the Hermitian symmetry $\hat{\eta}_{-n}=\hat{\eta}_n^*$; this is preserved by the forecast operator because $\omega_{-n}=-\omega_n$, so the implementation stores only the $N/2+1$ nonnegative wavenumbers. The FFT formulation assumes a periodic domain. For the open-boundary configuration of Section~\ref{sec:open_boundary_test}, periodicity is enforced via wave-absorption sponge layers on a sufficiently extended domain so that reflections are negligible.

For the dispersion frequency, to leading order one can simply use the deep-water relation $\omega_n=\text{sign}(k_n)\sqrt{g\lvert k_n\rvert}$. We adopt the global corrected-dispersion approximation used in LWT--CDR formulations \cite{Desmars2020ExperimentalGauges,Desmars2023NonlinearWaves}. The implementation first forms the surface Stokes-drift proxy
\begin{equation}
u_s = \sum_{n=1}^{N/2+1} a_n^2\omega_n k_n,
\end{equation}
where $a_n$ is the real, positive modal amplitude and the sum is restricted to positive wavenumbers to avoid double counting. The implementation uses the standard unnormalized forward discrete FFT, so $a_n=2\lvert\hat{\eta}^{\mathrm{FFT}}_n\rvert/N$; equivalently, under the normalized Fourier-series convention written above, $a_n=2\lvert\hat{\eta}_n\rvert$ (with the zero and Nyquist modes treated separately). Following the global LWT--CDR approximation, the wave-generated drift is represented by an effective advective correction $U_{\mathrm{eff}}=u_s/2$, giving
\begin{equation}
\omega_{\text{CDR},n} = \omega_n + \frac{1}{2}k_n u_s.
\end{equation}
This is an approximate global phase-speed correction for a multimode field; it is not interpreted here as an exact mode-by-mode depth average of the broadband Stokes-drift profile.

\subsection{Analysis Step}

When a new measurement $\mathbf{y}(t)$ arrives, we update each ensemble member to bring it closer to the observations. This is done in several sub-steps.

\textbf{Step 1: Compute ensemble statistics.} First, we compute the ensemble mean,
\begin{equation}
\bar{\mathbf{x}}(t) = \frac{1}{N_e}\sum_{i=1}^{N_e}\mathbf{x}^{(i)}(t),
\end{equation}
which is our best estimate of $\mathbf{x}^*(t)$ before incorporating the new measurement (note that, by construction, $\bar{\mathbf{x}}(0)\approx\mathbf{0}$). Next, we compute the ensemble anomaly matrix, which captures how each member deviates from the mean,
\begin{equation}
\mathbf{A}(t) = \mathbf{X}(t)-\bar{\mathbf{x}}(t)\mathbf{1}^\top \in \mathbb{R}^{N\times N_e},
\end{equation}
where $\mathbf{1}=[1,\ldots,1]^\top\in\mathbb{R}^{N_e}$, so that column $i$ of $\mathbf{A}(t)$ is $\mathbf{x}^{(i)}(t)-\bar{\mathbf{x}}(t)$ and element-wise $A_{ni}=x_n^{(i)}(t)-\bar{x}_n(t)$.

\textbf{Step 2: Map state to observation space.} We only have measurements at $P$ probe locations, not at all $N$ grid points. The observation operator $\mathbf{H}\in\mathbb{R}^{P\times N}$ extracts the elevations at probe locations from the full state vector. When probes coincide with grid nodes, $\mathbf{H}$ reduces to a selection matrix with exactly one entry equal to $1$ per row,
\begin{align}
\mathbf{H}_{jn}=\begin{cases}1 & \text{if grid point }n\text{ corresponds to probe }j,\\0 & \text{otherwise};\end{cases}
\end{align}
for off-grid or moving probes (Sec.~\ref{sec:nonuniform_spacing} and \ref{sec:moving_probes}), each probe is assigned to its nearest grid node at every assimilation time, so $\mathbf{H}$ retains this form and the probe position is represented to within $\Delta x/2\approx2$ m. For each ensemble member, we compute the predicted observation,
\begin{equation}
\tilde{\mathbf{y}}^{(i)}(t)=\mathbf{H}\mathbf{x}^{(i)}(t)\in\mathbb{R}^P,
\end{equation}
and collect these into a matrix $\tilde{\mathbf{Y}}(t)=[\tilde{\mathbf{y}}^{(1)}(t),\ldots,\tilde{\mathbf{y}}^{(N_e)}(t)]=\mathbf{H}\mathbf{X}(t)\in\mathbb{R}^{P\times N_e}$. Similarly, the observation anomaly matrix is
\begin{equation}
\mathbf{D}(t)=\tilde{\mathbf{Y}}(t)-\bar{\tilde{\mathbf{y}}}(t)\mathbf{1}^\top \in \mathbb{R}^{P\times N_e},
\end{equation}
with $\bar{\tilde{\mathbf{y}}}(t)=\tfrac{1}{N_e}\sum_{i=1}^{N_e}\tilde{\mathbf{y}}^{(i)}(t)$.

\textbf{Step 3: Compute Kalman gain.} The Kalman gain $\mathbf{K}(t)\in\mathbb{R}^{N\times P}$ determines how much we trust the measurements versus the model. Following the stochastic ensemble Kalman filter formulation of Burgers et al. \cite{Burgers1998AnalysisFilter} and Evensen \cite{Evensen2003TheImplementation,Evensen2009DataFilter}, it is computed as
\begin{equation}
\mathbf{K}(t) = \underbrace{\mathbf{A}(t)\mathbf{D}(t)^\top}_{N\times P}\left(\underbrace{\mathbf{D}(t)\mathbf{D}(t)^\top}_{P\times P}+(N_e-1)\mathbf{R}\right)^{-1},
\end{equation}
where $\mathbf{R}=\sigma_m^2\mathbf{I}_P\in\mathbb{R}^{P\times P}$ is the measurement noise covariance matrix. We assume that each measurement $y_j$ is corrupted by noise $\nu_j\sim\mathcal{N}(0,\sigma_m^2)$, with errors at different probes uncorrelated; the diagonal entries $R_{jj}=\sigma_m^2$ represent the variance of the noise at each probe, while $R_{jk}=0$ for $j\ne k$.

The term $\mathbf{A}(t)\mathbf{D}(t)^\top$ represents the state-observation cross-covariance, up to the common factor $1/(N_e-1)$: it describes how ensemble deviations of the state from its mean are correlated with deviations of the predicted observations from their ensemble mean. When an actual measurement differs from its predicted value, this cross-covariance determines how the resulting innovation is distributed from observation space to the full state. The second term, $\mathbf{D}(t)\mathbf{D}(t)^\top+(N_e-1)\mathbf{R}$, represents the total uncertainty in observation space.

\textbf{Step 4: Update each ensemble member.} Following the stochastic (perturbed-observation) variant of the EnKF \cite{Burgers1998AnalysisFilter}, each ensemble member is updated based on the \textit{innovation}, which is the difference between the actual measurement and the predicted observation,
\begin{equation}
\mathbf{x}^{(i)}_{\text{updated}}(t) = \mathbf{x}^{(i)}(t) + \mathbf{K}(t)\underbrace{\left(\mathbf{y}(t)+\boldsymbol{\nu}^{(i)}-\tilde{\mathbf{y}}^{(i)}(t)\right)}_{\text{innovation}},
\end{equation}
where $\boldsymbol{\nu}^{(i)}\sim\mathcal{N}(\mathbf{0},\mathbf{R})$ is perturbed observation noise added to each member. In the stochastic EnKF, these perturbed observations are used to recover the appropriate analysis covariance in expectation; omitting them from this stochastic update would generally underestimate the ensemble spread. Deterministic alternatives such as the Ensemble Transform Kalman Filter (ETKF) avoid sampling noise but require more elaborate square-root operations; for the present problem the stochastic variant is sufficient and simpler to implement.

We note that the LWT-based reduced-order forecast used here cannot represent bound-wave components or other $\mathcal{O}(\varepsilon^2)$ nonlinearities present in the true field. The resulting model mismatch is therefore not purely Gaussian and is expected to contribute increasingly to reconstruction error as $\varepsilon$ grows; the present experiments do not uniquely separate this contribution from sensing and filter effects.

Repeated assimilation cycles can cause two problems. First, the ensemble spread can become too small (overconfidence), so that the filter underweights new measurements. To counteract this, we use innovation-driven additive inflation, following adaptive innovation-based covariance estimation and additive-inflation approaches \cite{Berry2013AdaptiveEnKF,Sommer2018AdditiveInflation}. Before each analysis, let $\mathbf{d}=\mathbf{y}-\mathbf{H}\bar{\mathbf{x}}$ be the forecast innovation and $s_n^2$ the unbiased ensemble variance at grid point $n$,
\begin{equation}
s_n^2=\frac{1}{N_e-1}\sum_{i=1}^{N_e}\left(x_n^{(i)}-\bar{x}_n\right)^2,\qquad \bar{x}_n=\frac{1}{N_e}\sum_{i=1}^{N_e}x_n^{(i)}.
\end{equation}
We compute
\begin{equation}
E=\frac{\mathbf{d}^{\top}\mathbf{d}}{P},\qquad V=\max\left(\frac1P\sum_{j=1}^{P}s_{n_j}^2,\frac1{|\mathcal W|}\sum_{n\in\mathcal W}s_n^2\right)+\sigma_m^2,
\end{equation}
where $n_j$ is the grid index of probe $j$ and $\mathcal W$ is the reconstruction region. Both quantities are exponentially smoothed with weight $\beta=1-\exp(-\Delta t_a/\tau)$ and memory $\tau=8$ s, initialized from the first analysis. After the analysis, we add spatially correlated perturbations with variance scale
\begin{equation}
q=\kappa\Delta t_a\max(\overline E-\overline V,0),\qquad \kappa=0.1\,\mathrm{s}^{-1}.
\end{equation}
The additive perturbations are spatially correlated rather than white noise. Their spectral density is chosen proportional to $k^2S_{\mathrm{PM}}(k)$, where $S_{\mathrm{PM}}$ is a broad Pierson--Moskowitz spectrum with the prescribed peak period $T_p$. The factor $k^2$ is motivated by interpreting the dominant model error as a small horizontal displacement of the wave field: for a displacement $\delta x$, $\delta\eta \approx \delta x\,\partial\eta/\partial x$, so the corresponding error spectrum is weighted by $k^2$. Each random perturbation field is normalized to unit pointwise variance and subsequently multiplied by $\sqrt{q}$, giving perturbations with variance scale $q$. The ensemble-mean perturbation is removed at every grid point so that inflation increases the ensemble spread without changing the analysis mean. Finally, the spatial mean of each ensemble member is removed to prevent a drift in the mean water level.

The second problem is that, with a finite ensemble, the sample covariance $\mathbf{A}\mathbf{D}^\top$ can exhibit spurious long-range correlations, allowing a measurement at one probe to incorrectly influence the state far away. To suppress this, we apply a distance-dependent taper,
\begin{equation}
\left(\mathbf{A}(t)\mathbf{D}(t)^\top\right)_{{c}}=\mathbf{C}\odot\left(\mathbf{A}(t)\mathbf{D}(t)^\top\right),
\end{equation}
where $\mathbf{C}\in\mathbb{R}^{N\times P}$ is a correlation matrix whose entries decay smoothly with distance from each probe. We use the Gaspari-Cohn function \cite{Gaspari1999ConstructionDimensions} with localization parameter $L_c=100$ m ($\approx\lambda_p$, one peak wavelength) in both domains, defined such that the taper falls to zero at distance $2L_c$ from the probe. Distances are measured with periodic wrap-around in both domains, which has no effect in the open domain because every probe lies at least $5L_c$ from a boundary. Localizing $DD^\top$ would require a separate $P\times P$ observation-space taper. Here we localize only the state-observation cross-covariance $AD^\top$ and leave $DD^\top$ unlocalized; this asymmetric choice was sufficient for the small $P$ considered here.
\subsection{Spectral Filtering}

Although the LWT forecast is linear and therefore does not itself generate wavenumbers beyond the Nyquist limit through nonlinear products, two sources of spurious high-frequency energy can still contaminate the ensemble state:
\begin{enumerate}
\item \textbf{EnKF perturbations:} The stochastic analysis updates inject small-scale, grid-uncorrelated noise into the field at every assimilation step.
\item \textbf{Probe-coupling artifacts:} Sharp local corrections at probe locations during the analysis step produce ringing in spectral space, which projects onto the highest resolved wavenumbers.
\end{enumerate}
To suppress these, we apply a spectral low-pass filter at each time step,
\begin{align}
w(k)=\begin{cases}\exp\left[-d(k/k_c)^2\right] & k\le k_c,\\ 0 & k>k_c,\end{cases}
\end{align}
where $k_c=0.8k_{\text{Ny}}$ is the cutoff wavenumber (80\% of Nyquist) and $d$ is a dimensionless damping coefficient. We use a damping coefficient that scales quadratically with significant wave height, $d\propto H_s^2$, so that rougher sea states receive stronger spectral damping where high-wavenumber noise is most pronounced. The filter is applied in Fourier space by multiplying each coefficient $\hat{x}_n$ by $w(k_n)$ before evaluating the CDR drift. To keep the damping rate consistent when the numerical time step is changed, we write
\begin{equation}
d=\gamma_d\Delta t, \qquad \gamma_d=0.003\,\mathrm{s}^{-1}\left(\frac{H_s}{1\,\mathrm m}\right)^2,
\end{equation}
where $\gamma_d$ is the damping rate per unit physical time and $\Delta t$ is the time step at which the filter is applied. We note that the filter is discontinuous at $k=k_c$, jumping from $w=\exp[-d]$ to $0$; in practice this discontinuity has not produced visible Gibbs artefacts at our resolution, but a smoother super-Gaussian cutoff is a natural refinement. The computational cost per assimilation cycle is summarized in Table~\ref{tab:enkf_cost}.

\begin{table}[t]
\caption{Computational complexity of the principal operations in one EnKF assimilation cycle.}
\label{tab:enkf_cost}
\centering
\small
\begin{tabular}{ll}
\hline
\textbf{Operation} & \textbf{Cost} \\
\hline
Forecast (FFT for each member) & $\mathcal{O}(N_e N \log N)$ \\
Additive inflation (FFTs for each member) & $\mathcal{O}(N_e N \log N)$ \\
Predicted observations & $\mathcal{O}(P N_e)$ \\
Observation covariance $\mathbf{D}\mathbf{D}^\top$ & $\mathcal{O}(P^2 N_e)$ \\
Matrix inversion & $\mathcal{O}(P^3)$ \\
Ensemble update & $\mathcal{O}(N_e N P)$ \\
\hline
\end{tabular}
\end{table}

\begin{figure}[htbp]
\centering
\makebox[\linewidth][c]{\includegraphics[width=1.10\linewidth]{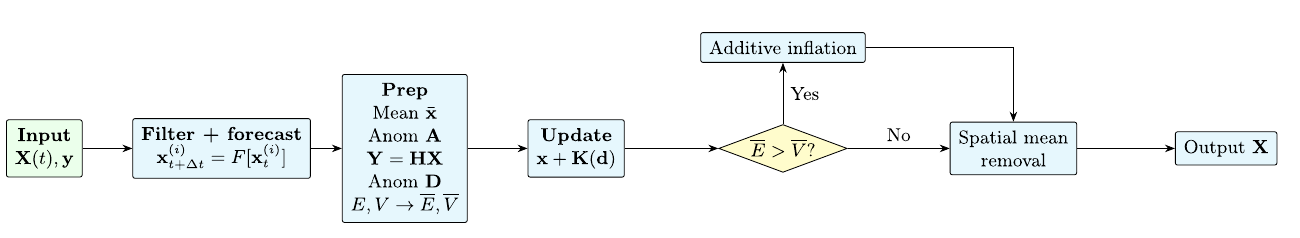}}
\caption{Flowchart of the EnKF-LWT reconstruction algorithm, showing the forecast, ensemble-statistics computation, measurement update, innovation-driven additive inflation, spatial-mean removal, and output of the updated ensemble.}
\label{fig:enkf_flowchart}
\end{figure}

For typical values ($N=256$, $N_e=100$, $P=4$), the ordering $P<N_e<N$ holds and the $\mathcal{O}(P^3)$ inversion is negligible, so the total cost per cycle is
\begin{equation}
C_{\text{total}} \approx \mathcal{O}(N_e N [\log N + P]).
\end{equation}
The timings in Sec.~\ref{sec:results} additionally include per-step diagnostic spectra and filter statistics, which share the same $\mathcal{O}(N_eN\log N)$ scaling. This efficiency enables faster-than-real-time reconstruction with the implementation, as quantified in Sec.~\ref{sec:results}. The complete EnKF-LWT reconstruction cycle is summarized in Figure~\ref{fig:enkf_flowchart}.

\section{Numerical Experiments}

This section describes the setup used to evaluate the EnKF-LWT method. We first define the wave conditions and error metrics, then describe two test scenarios. The first is a periodic boundary domain, where waves exiting one end of the domain re-enter from the other, effectively simulating an infinite repeating wave field; this idealized setup is used for parameter tuning and systematic testing. The second is an open boundary domain, where waves are generated at one end and absorbed at both ends to prevent reflections; this separate synthetic configuration tests the method under non-repeating wave conditions without treating the periodic and open cases as a controlled one-to-one comparison.

\subsection{Wave Conditions}

The reference wave fields are generated independently of the reconstruction algorithm using fourth-order HOS-Ocean \cite{Ducrozet2016HOSOcean}, with initial conditions sampled from a JONSWAP spectrum \cite{Hasselmann1973MeasurementsJONSWAP}. The periodic reference uses 256 spectral points over $10\lambda_p$, while the open-boundary reference uses 512 points over the extended $20\lambda_p$ domain. The HOS calculations assume deep water, use full fourth-order zero-padding dealiasing in the propagation direction, adaptive Runge--Kutta integration with tolerance $10^{-8}$, and a Dommermuth-type initialization ramp over $10T_p$; no breaking model, artificial viscosity, or additional HOS spectral filter is applied. For the open-boundary reference, HOS-Ocean relaxation/generation and absorption zones generate the nonlinear incoming field independently of the EnKF forecast. The Gaussian perturbations introduced below in the reconstruction model are used only to maintain ensemble spread upstream and are not used to generate the HOS reference field. The JONSWAP spectrum is characterized by three parameters: the spectral significant wave height $H_s\equiv H_{m0}\approx4\sigma_\eta$ , the peak period $T_p$ (the period of the most energetic waves), and the peak enhancement factor $\gamma$ (which controls the spectral bandwidth and is fixed at $3.3$ throughout this work). From these parameters, we derive the peak wavelength using the deep-water dispersion relation $\lambda_p = gT_p^2/(2\pi)$ and the wave steepness $\varepsilon = \pi H_s/\lambda_p$.

In this work, the peak period is held constant at $T_p = 8$ s across all experiments, giving $\lambda_p = 99.9$ m. Only $H_s$ (and hence $\varepsilon$) is varied. This simplification ensures consistent spatial resolution across all cases. For context, $\varepsilon=\pi/30\approx0.10$ and $\varepsilon=\pi/15\approx0.21$ are useful reference steepness values \cite{Holthuijsen2007WavesWaters}; wave breaking in irregular seas, however, does not occur at a universal threshold of $\varepsilon=k_pH_s/2$.

Three sea states are tested, ranging from slight ($\varepsilon = 0.025$, $H_s = 0.80$ m) to rough ($\varepsilon = 0.10$, $H_s = 3.18$ m). The lowest $H_s$ values are smaller than typical ocean waves for this period, but the underlying physics remains valid.

\subsection{Error Metrics}

To quantify reconstruction accuracy, we compare the reconstructed surface $\eta_n$ to the true (reference) surface $\eta_n^{*}$ at each grid point $n = 1,\ldots,N$. Two metrics are used: the mean absolute error,
\begin{equation}
\text{MAE} = \frac{1}{N}\sum_{n=1}^{N}\left|\eta_n - \eta_n^{*}\right|,
\end{equation}
and the root mean square error,
\begin{equation}
\text{RMSE} = \sqrt{\frac{1}{N}\sum_{n=1}^{N}\left(\eta_n - \eta_n^{*}\right)^2}.
\end{equation}
Both metrics have units of meters. To facilitate comparison across different sea states, we normalize these errors by each realization's empirical $H_s$, giving the normalized RMSE as $\text{NRMSE} = \text{RMSE}/H_s$; a normalized error of $0.05$ means the typical reconstruction error is $5\%$ of the significant wave height. In both domains, the empirical height is $H_s^{\text{emp}}=4\sqrt{\mathrm{Var}[\eta^*(x,t)]}$, computed over $0<t/T_p\leq100$ and the reconstruction region: the full periodic domain or the central open-boundary region. The target $H_s$ used by the solver is unchanged. To assess robustness, each experiment is evaluated over $18$ independent realizations, each with its own HOS-Ocean reference field, ensemble initialization and measurement-noise sequence, and we report both the mean error and its population standard deviation across these runs. Realizations 0 and 1 informed development and are excluded from the final figures and accuracy statistics. Realizations 2--19 are evaluated with the protocol fixed; all reported accuracy statistics use these 18 evaluation realizations, and representative snapshots use realization 2. Shaded bands show the mean plus or minus one population standard deviation across the 18 runs. Late-time NRMSE is the root mean square of the instantaneous NRMSE over $50<t/T_p\leq100$.

\subsection{Test Case: Periodic Domain}

The first set of experiments uses a periodic domain, where waves exiting one boundary re-enter from the other. This idealized setup allows systematic parameter tuning without boundary effects. The domain spans $L = 10\lambda_p$ (approximately $1$ km) and is discretized with $N = 256$ grid points, so $\Delta x = L/N \approx 3.9$ m. Simulations run for $t_{\text{sim}} = 100\,T_p$ ($800$ s) with a sampling frequency of $f_s = 16\,T_p^{-1}$ ($2$ Hz), corresponding to an assimilation interval of $\Delta t_a = T_p/16$ ($0.5$ s).

Several parameters are varied to evaluate their influence on reconstruction accuracy: wave steepness ($\varepsilon = 0.025, 0.05, 0.10$), measurement error ($\sigma_m = 0.01, 0.1, 0.2$ m), number of probes ($P = 2, 3, 4, 5$), assimilation interval ($T_p/\Delta t_a = 4, 5.3, 8, 16$), probe spacing variability ($\sigma_{\Delta x}/\lambda_p = 0.5, 1.0, 1.5$), and probe velocity ($v_p/c_{g,p} = \pm 0.5, \pm 1.0, \pm 2.0$, where $c_{g,p} = gT_p/(4\pi) = 6.25$ m/s is the group velocity at the peak frequency).

\subsection{Open-Boundary Synthetic Test}
\label{sec:open_boundary_test}

As a separate non-repeating synthetic test, we use an open boundary domain with wave generation and absorption zones, where waves enter from one side and exit at the other. The domain consists of a left absorption zone ($L_{\text{abs},1} = 3\lambda_p$), a generation zone ($L_{\text{gene}} = 2\lambda_p$), a central reconstruction region ($L = 10\lambda_p$), and a right absorption zone ($L_{\text{abs},2} = 5\lambda_p$), for a total domain length of $20\lambda_p$. The grid is correspondingly extended to $N = 512$ points so that the spatial resolution $\Delta x \approx 3.9$ m matches the periodic case. Reconstruction runs for $t_{\text{sim}} = 100\,T_p$ ($800$ s), after a $50\,T_p$ start-up time to let the waves form.

Inside the central and generation regions, waves propagate freely ($w = 1$); near the outer boundaries they are gradually damped to suppress reflections. The damping is applied as a per-step multiplicative factor in physical space,
\begin{align}
w(x) =
\begin{cases}
1, & x \in \text{(central + generation region)}, \\[2pt] 1 - d_a \sin^2\!\left(\dfrac{\pi}{2}s(x)\right), & x \in \text{(absorption zone)},
\end{cases}
\end{align}
where $s(x) \in [0, 1]$ is the distance from the inner edge of the absorption zone to point $x$, normalized by the zone width ($L_{\text{abs},1}$ or $L_{\text{abs},2}$ as appropriate), and $d_a = 0.05$ is the damping strength at the $\Delta t = 0.5$ s step used here. By construction, $s = 0$ at the inner edge of the absorption zone (no damping, smooth match to the free-propagation region) and $s = 1$ at the outer boundary (maximum damping). The $\sin^2$ form has the advantage that its derivative is exactly zero at both ends, ensuring a smooth transition that minimizes spurious reflections; a hyperbolic-tangent profile is an alternative offering an adjustable steepness parameter, but does not provide this exact-zero-derivative property.

In the generation zone, new waves continuously enter the domain. Since the reconstruction has no prior information upstream, Gaussian noise is added at every time step throughout the upstream region ($x < 5\lambda_p$, comprising the left absorption and generation zones) to maintain ensemble spread: $\eta(x) \leftarrow \eta(x) + \xi$, where $\xi \sim \mathcal{N}(0, \sigma_g^2)$ with $\sigma_g = H_s/20$ at $\Delta t = 0.5$ s.

Since the generated waves are random, $H_s$ varies slightly in space and time. To normalize open-boundary errors, we compute the empirical significant wave height from the reference data as $H_s^{\text{emp}}=4\sqrt{\mathrm{Var}[\eta(x,t)]}$ in the central reconstruction region for each realization. Errors are evaluated in this same region, excluding the source and absorption zones. The empirical values are close to the target parameters (Table~\ref{tab:wave_height_comparison}). The target $H_s$ sets damping and initial spread; availability of $H_s$ and $T_p$ is assumed.

\begin{table}[t]
\caption{Target and empirical significant wave height for open-boundary simulations. Empirical values are the mean $\pm$ one population standard deviation over 18 evaluation realizations; each realization's own empirical height is used for normalization.}
\label{tab:wave_height_comparison}
\centering
\small
\begin{tabular}{llll}
\hline
\textbf{Sea state} & \textbf{$\varepsilon$ [-]} & \textbf{Target $H_s$ [m]} & \textbf{Empirical $H_s$ [m]} \\
\hline
3 (Slight) & 0.025 & 0.795 & $0.796\pm0.006$ \\
4 (Moderate) & 0.05 & 1.590 & $1.578\pm0.012$ \\
5 (Rough) & 0.10 & 3.181 & $3.120\pm0.025$ \\
\hline
\end{tabular}
\end{table}

\label{results and discussion}

\section{Results}
\label{sec:results}

This section presents the reconstruction results for both periodic and open-boundary domains. We first tune the EnKF parameters, then systematically vary wave steepness, measurement error, probe configuration, and assimilation interval. The method is finally evaluated in a separate open-boundary synthetic configuration and compared to the literature.

\subsection{Periodic Boundary Domain}

\subsubsection{Representative Reconstruction}

\begin{figure}[htbp]
\centering
\includegraphics[width=0.950\linewidth]{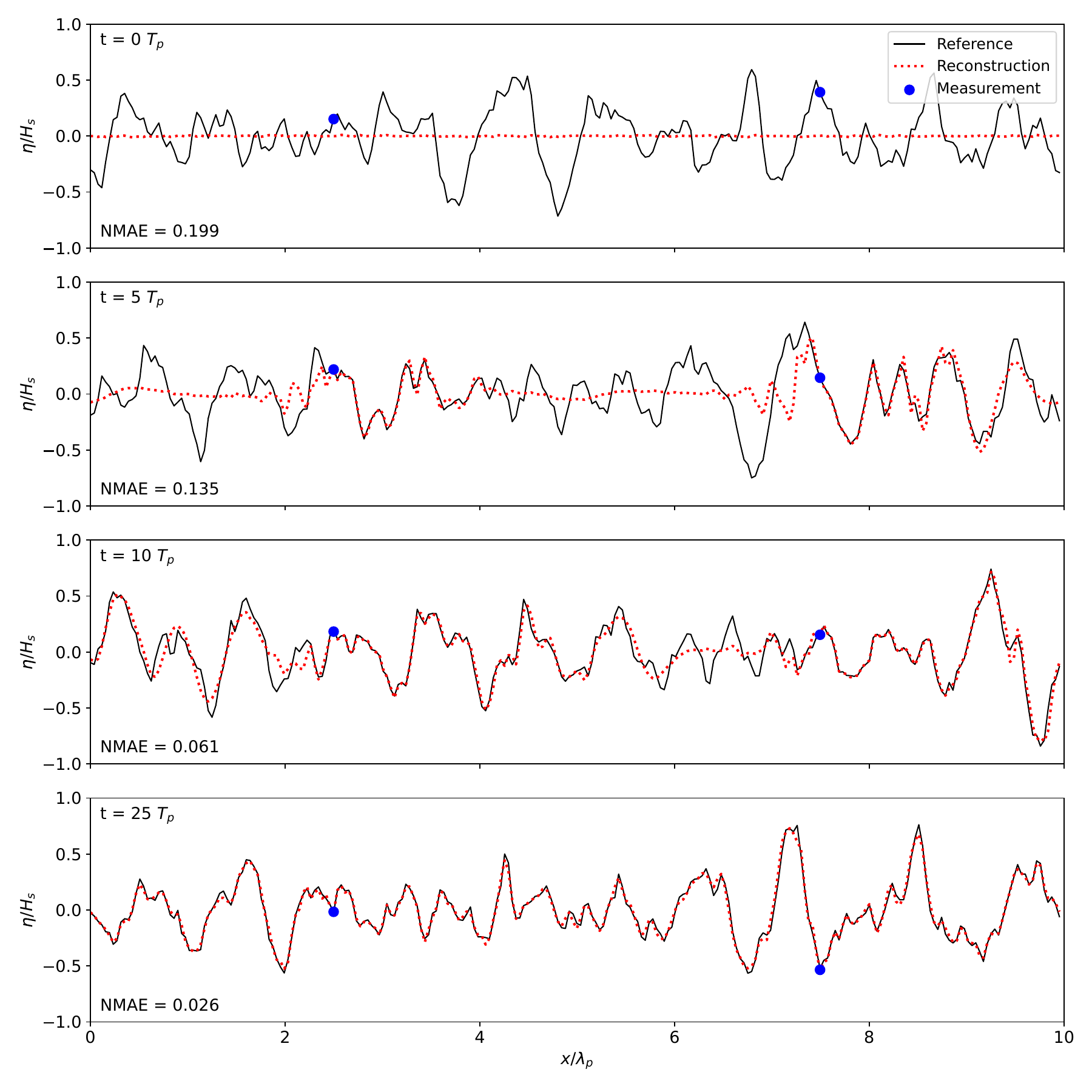}
\caption{Representative reconstruction in a periodic domain showing convergence from a zero-mean initial ensemble to the true wave surface. Conditions: $H_s^{\text{emp}}=1.59$ m, $\varepsilon=0.05$, $P=2$ probes, $\sigma_m/H_s^{\text{emp}}=0.006$, $T_p/\Delta t_a=16$. Realization 2 is shown; the initial measurement markers are simulated for display and are not assimilated.}
\label{fig:typical}
\end{figure}

A representative reconstruction in a periodic domain of length $L=10\lambda_p$ is shown in Figure~\ref{fig:typical}. Starting from a zero-mean ensemble (a flat sea), the EnKF gradually converges to the true wave surface as measurements are assimilated. By $t=25\,T_p$ the normalized MAE reaches $0.026$, i.e., the typical reconstruction error is approximately $2.6\%$ of $H_s$. The figure uses $P=2$ to illustrate convergence under the most sparse plausible sensing; the systematic studies below show that increasing the probe count improves accuracy, and $P=4$ is adopted as the default thereafter.

\subsubsection{Parameter Tuning}

The EnKF performance depends on several tuning parameters: the additive inflation rate $\kappa$ and memory $\tau$, ensemble size $N_e$, localization radius $L_{\text{c}}$, initial ensemble variance $\sigma_{\text{initial}}^2$, and spectral filter parameters (cutoff wavenumber $k_c$ and damping strength $d$). Parameter choices were based on exploratory tests using realizations 0 and 1, with late-time NRMSE ($t/T_p>50$) as the primary performance metric and filter stability as an additional criterion. The additive-inflation rate was varied manually, while the memory time was fixed at $\tau=8$ s ($=T_p$) without a dedicated sweep. These tests were intended to identify a robust working parameter set rather than to perform a systematic optimization.

The resulting parameter values are $\kappa=0.1\,\mathrm{s}^{-1}$, $\tau=8$ s, $N_e=100$, $L_{{c}}=100$ m ($\approx\lambda_p$), and $\sigma_{\text{initial}}^2=(H_s/20)^2$. For the spectral filter, the cutoff was set to $k_c=0.8\,k_{\text{Ny}}$ with $k_{\text{Ny}}=\pi N/L$, and the damping rate was chosen as $\gamma_d=0.003\,\mathrm{s}^{-1}(H_s/1\,\text{m})^2$ to scale with sea-state roughness. These values are used throughout.

\subsubsection{Effect of Wave Steepness}

\begin{figure}[htbp]
\centering
\includegraphics[width=0.720\linewidth]{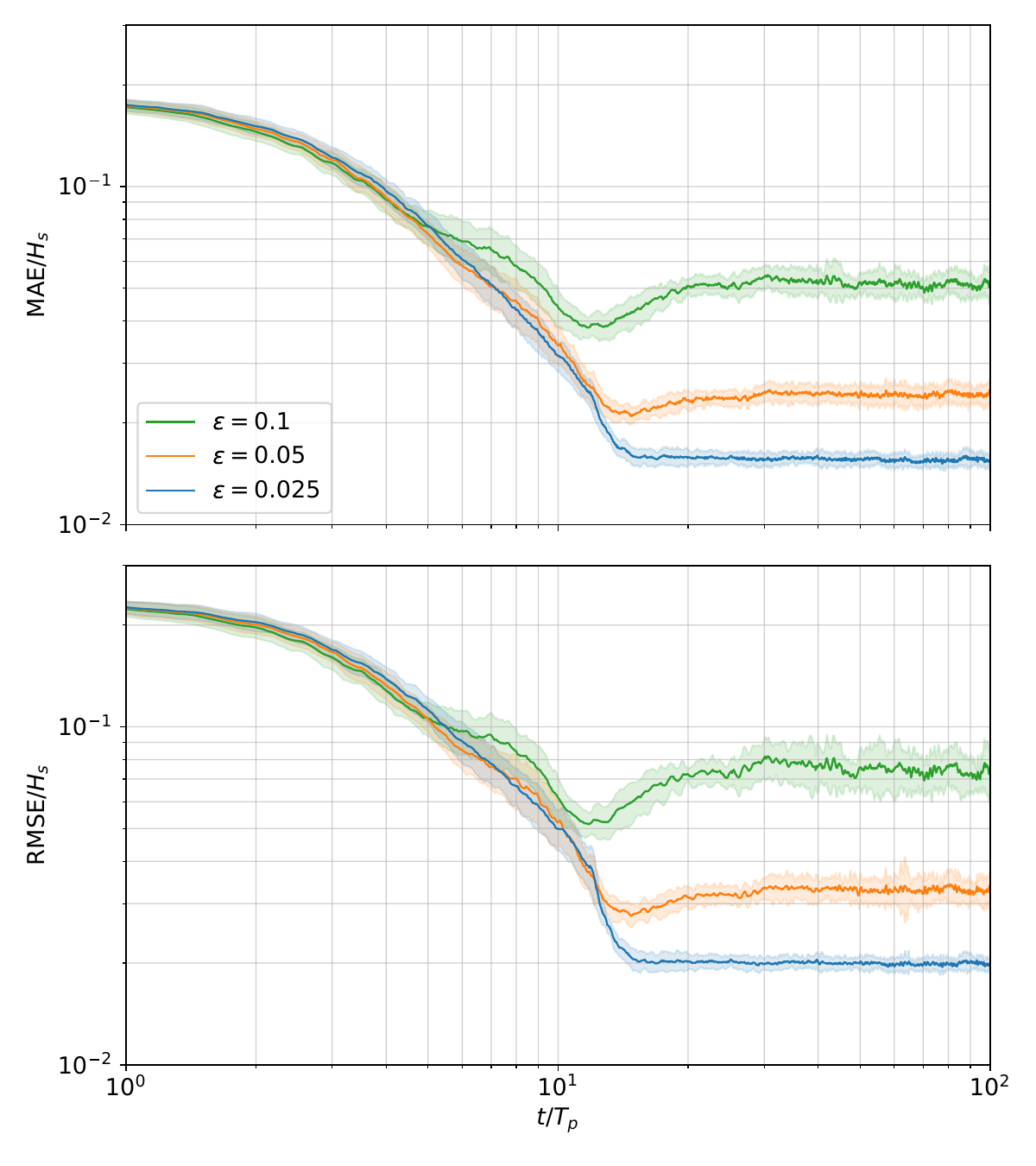}
\caption{Effect of wave steepness on reconstruction accuracy. Normalized MAE (top) and RMSE (bottom) decrease with time and increase with steepness. The dip near $t/T_p=10.5$ is a recurrence specific to the periodic configuration (see text). Conditions: $P=4$ probes, $\sigma_m=0.01$ m. Shaded regions indicate standard deviation over $18$ runs.}
\label{fig:steepness}
\end{figure}

Individual simulations converge to a steady error plateau and exhibit small oscillations around it. To obtain statistically meaningful results, each experiment is repeated over $18$ independent evaluation realizations, and we report the mean error and the standard deviation. Figure~\ref{fig:steepness} shows the normalized MAE and RMSE as functions of time for three wave-steepness values ($\varepsilon=0.025,\,0.05,\,0.10$), using $P=4$ evenly spaced ($2.5\,\lambda_p$ apart) probes with measurement error $\sigma_m=0.01$ m.

Reconstruction accuracy decreases with increasing wave steepness. This trend is consistent with increasing reduced-order model mismatch as nonlinear wave interactions become stronger, although the present experiments do not isolate this contribution from sensing and filtering effects. At the highest tested steepness ($\varepsilon=0.10$), late-time NRMSE is $0.0750\pm0.0035$; at $\varepsilon=0.025$ and $0.05$ it is $0.0199\pm0.0003$ and $0.0330\pm0.0012$, respectively.

A notable feature in Figure~\ref{fig:steepness} is the repeatable dip in error around $t/T_p\approx10.5$. We treat this as a recurrence specific to the finite periodic configuration rather than assign it to a unique physical mechanism. Several characteristic recurrence times of the discretized periodic domain are of order $10T_p$, and the present experiments do not distinguish among them. The dip is absent from the separate open-boundary test below, which is consistent with its dependence on the periodic configuration. After $t/T_p>50$ the error settles to a stable plateau.

\subsubsection{Effect of Measurement Error}

\begin{figure}[htbp]
\centering
\includegraphics[width=1.050\linewidth]{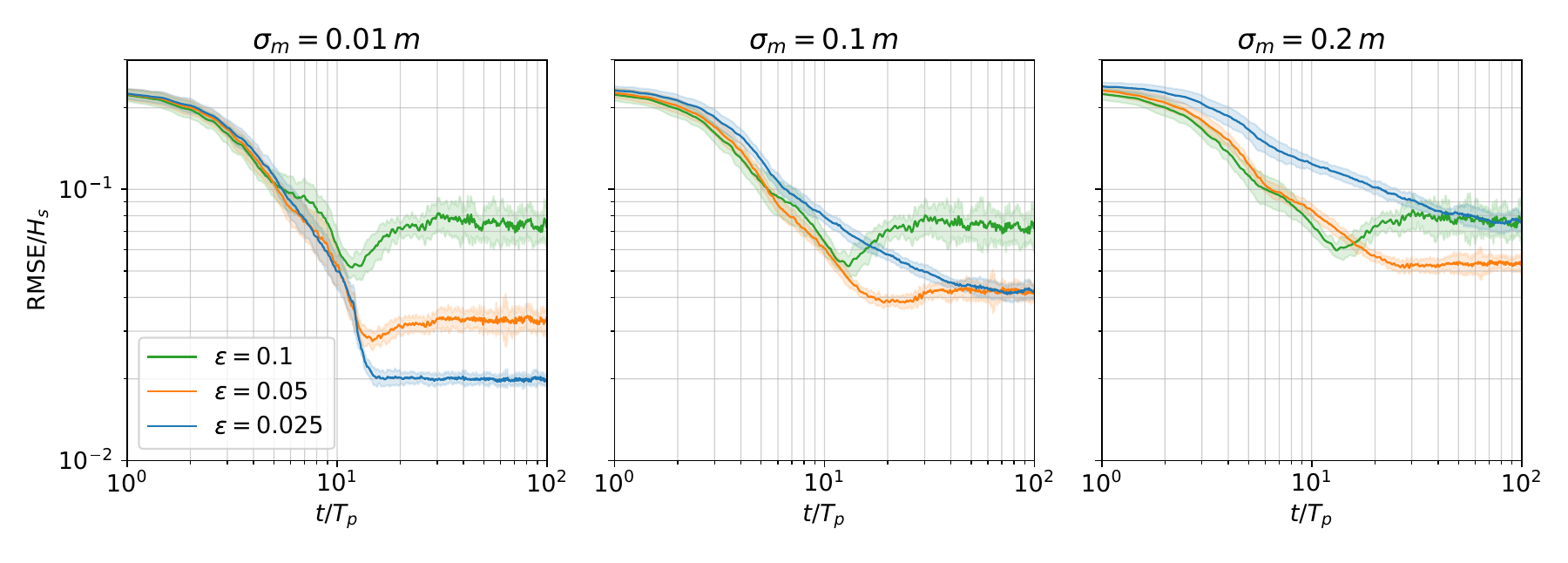}
\caption{Effect of measurement error on reconstruction accuracy. Low-steepness cases are more sensitive to measurement noise. Conditions: $P=4$ probes, $\sigma_m=0.01$, $0.1$, $0.2$ m. Shaded regions indicate standard deviation over $18$ runs.}
\label{fig:measurement_error}
\end{figure}

We repeat the same experiment for different values of the measurement error $\sigma_m$. Figure~\ref{fig:measurement_error} shows the resulting NRMSE curves for $\sigma_m=0.01$, $0.1$, and $0.2$ m. For low wave steepness, increasing $\sigma_m$ noticeably degrades reconstruction accuracy, whereas for high steepness the error remains essentially unchanged. This asymmetry occurs because the relative impact of measurement noise scales with the wave amplitude. For example, at $\varepsilon=0.025$ ($H_s=0.80$ m) a measurement error of $\sigma_m=0.2$ m represents $25\%$ of $H_s$, whereas at $\varepsilon=0.10$ ($H_s=3.18$ m) the same error represents only $6.3\%$ of $H_s$.

\subsubsection{Effect of Number of Probes}

\begin{figure}[htbp]
\centering
\includegraphics[width=0.720\linewidth]{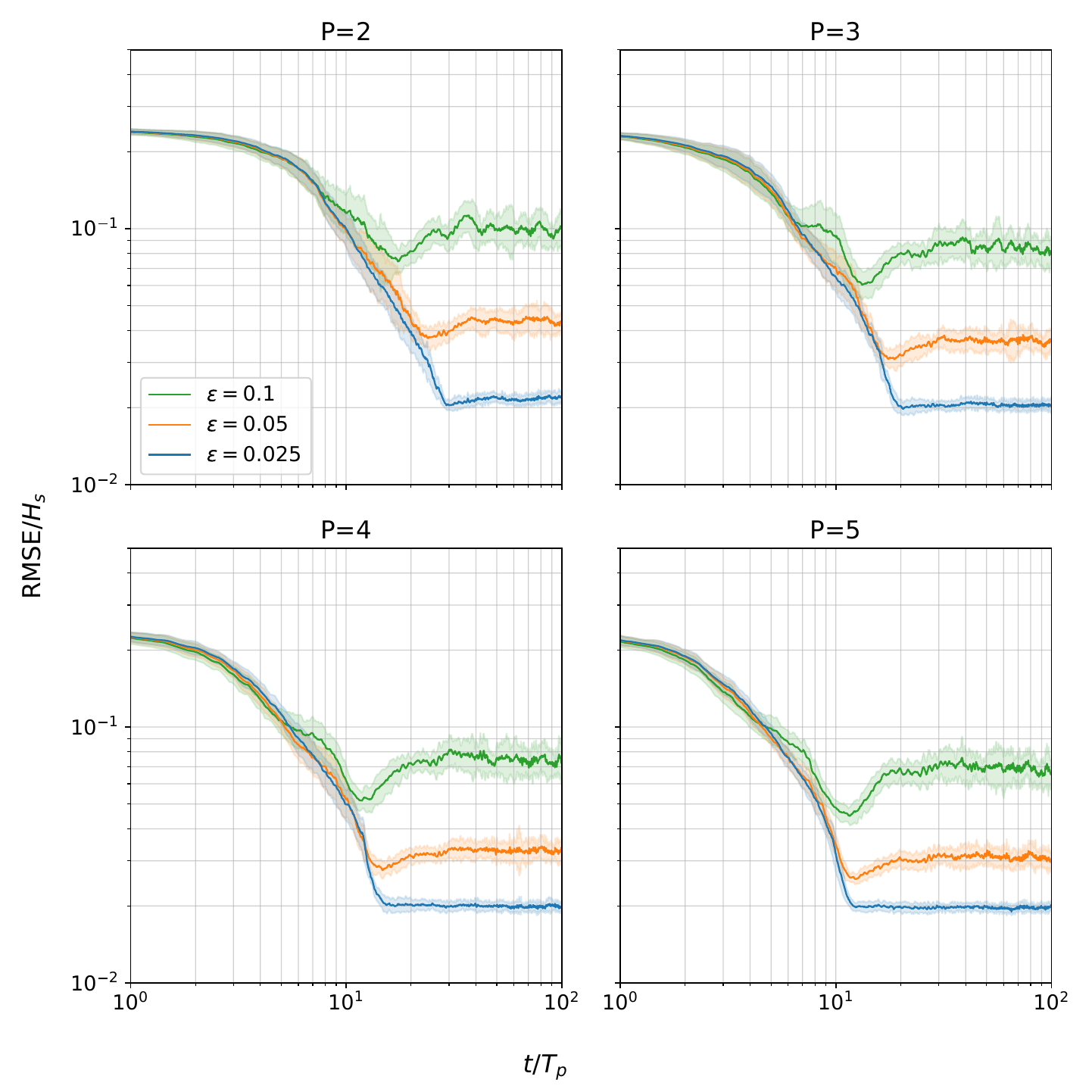}
\caption{Effect of number of probes on reconstruction accuracy. Four probes provide a good balance between accuracy and cost. Conditions: $\sigma_m=0.01$ m. Shaded regions indicate standard deviation over $18$ runs.}
\label{fig:nr_probes}
\end{figure}

We next examine the influence of the number of probes by repeating the experiment with $P=2,3,4,5$, all with $\sigma_m=0.01$ m. The results, in Figure~\ref{fig:nr_probes}, show that two probes in a $10\lambda_p$ domain give late-time NRMSE $0.0217$, $0.0438$, and $0.1000$ at increasing steepness; they form a stable plateau at low steepness. Increasing to $P=3$ or $P=4$ improves performance; at $\varepsilon=0.10$, the mean late-time NRMSE decreases to $0.0847$ and $0.0750$, respectively. Further increasing to $P=5$ yields only minor improvements across all conditions, so $P=4$ probes (one per $2.5\,\lambda_p$) is adopted as a reasonable balance between accuracy and instrumentation cost.

\subsubsection{Effect of Non-Uniform Probe Spacing}
\label{sec:nonuniform_spacing}

\begin{figure}[htbp]
\centering
\includegraphics[width=0.920\linewidth]{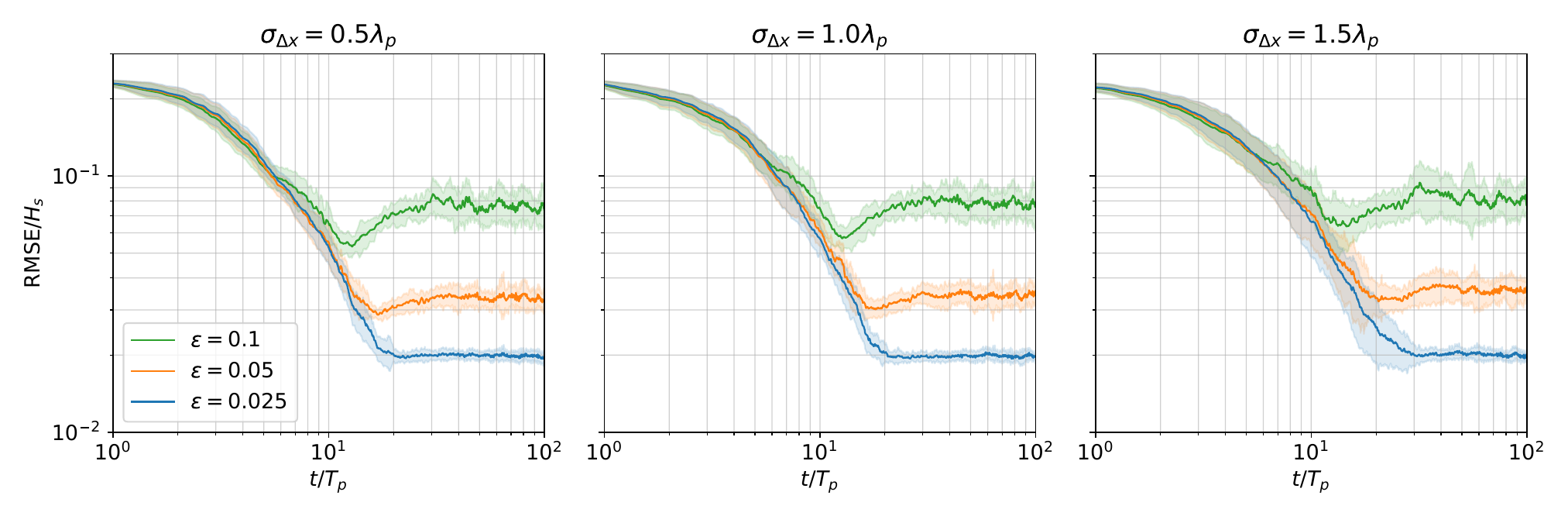}
\caption{Effect of non-uniform probe spacing on reconstruction accuracy. Moderate spacing variability does not degrade performance. Conditions: $P=4$ probes, $\sigma_m=0.01$ m, $\sigma_{\Delta x}/\lambda_p=0.5$, $1.0$, $1.5$. Shaded regions indicate standard deviation over $18$ runs.}
\label{fig:non-uniform}
\end{figure}

Having established the required number of probes, we examine whether their precise arrangement affects performance. We repeat the experiment with $P=4$ probes having nominal spacing $\Delta x/\lambda_p=2.5$, but with random perturbations characterized by standard deviation $\sigma_{\Delta x}$. Figure~\ref{fig:non-uniform} shows results for $\sigma_{\Delta x}/\lambda_p=0.5$, $1.0$, and $1.5$. Moderate non-uniformity does not degrade reconstruction performance. At the largest tested perturbation, $\sigma_{\Delta x}/\lambda_p=1.5$, late-time NRMSE at $\varepsilon=0.10$ is $0.0817\pm0.0070$, compared with $0.0750\pm0.0035$ for uniform spacing. This robustness to irregular spacing is encouraging for practical applications where exact probe positioning is rarely feasible.

\subsubsection{Effect of Assimilation Interval}

\begin{figure}[htbp]
\centering
\includegraphics[width=0.720\linewidth]{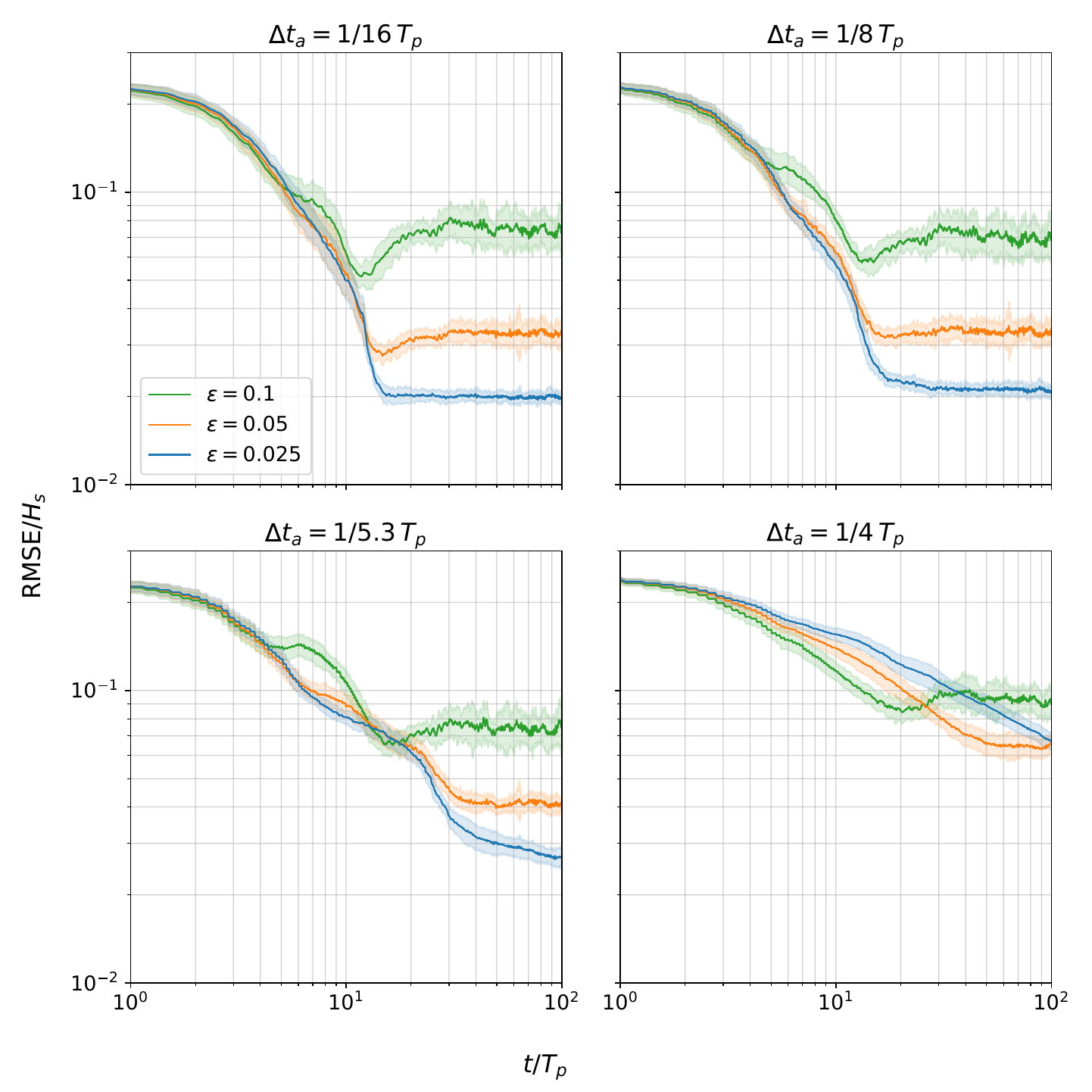}
\caption{Effect of assimilation interval on reconstruction accuracy. Longer intervals degrade performance due to temporal undersampling of the high-frequency tail. Conditions: $P=4$ probes, $\sigma_m=0.01$ m, $T_p/\Delta t_a=16,\,8,\,5.3,\,4$. Shaded regions indicate standard deviation over $18$ runs.}
\label{fig:assimilation_freq}
\end{figure}

We test the role of measurement frequency by varying the assimilation interval $\Delta t_a$. Figure~\ref{fig:assimilation_freq} shows results for $T_p/\Delta t_a=16,\,8,\,5.3$, and $4$, using $P=4$ probes with $\sigma_m=0.01$ m. Increasing $\Delta t_a$ to $T_p/8$ yields little change in error and slightly improves the highest-steepness case; the longest interval, $T_p/4$, increases mean late-time NRMSE to $0.0764$, $0.0647$, and $0.0933$ at increasing steepness. This follows from sampling theory: at $T_p/\Delta t_a=4$, the temporal Nyquist frequency is $f_{\text{Ny}}=1/(2\Delta t_a)=2/T_p=0.25$ Hz. While this still resolves the peak frequency $f_p=1/T_p=0.125$ Hz, it falls well below the highest spatially resolved wave frequency $\sqrt{gk_{\text{Ny}}}/(2\pi)\approx0.45$ Hz, so the spectral tail aliases and reconstruction error increases.

\subsubsection{Effect of Moving Probes}
\label{sec:moving_probes}

We finally examine probes moving through the domain at constant velocity $v_p$. Three speeds are tested: $\lvert v_p\rvert=0.5,\,1.0$, and $2.0$ times the peak group velocity $c_{g,p}=6.25$ m/s, with probes moving either with ($+$) or against ($-$) the wave-propagation direction.

\begin{figure}[htbp]
\centering
\includegraphics[width=0.920\linewidth]{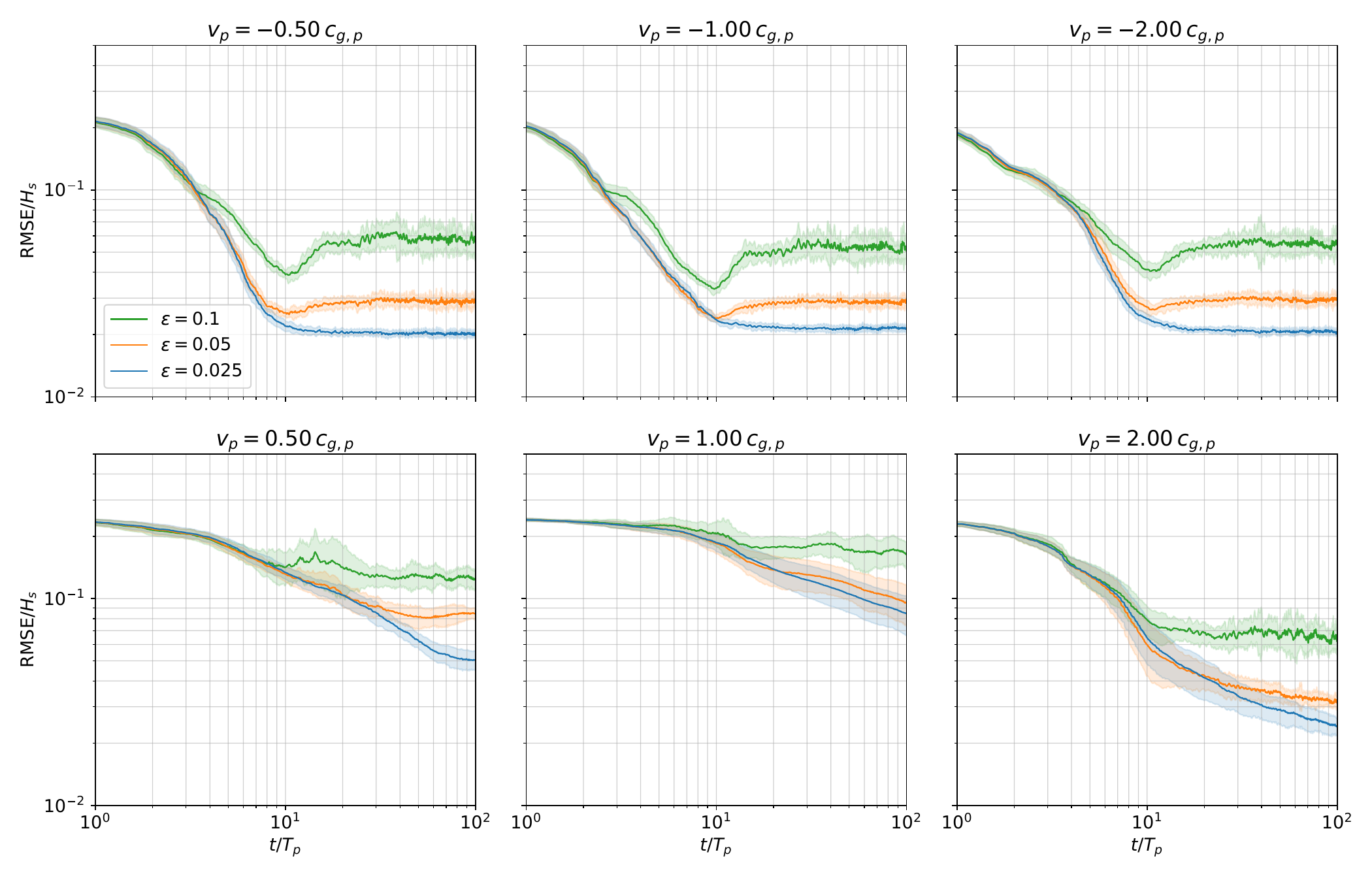}
\caption{Effect of probe velocity on reconstruction accuracy. Counter-wave probes (top row, $v_p<0$) remain close to the fixed-probe behavior, while co-moving performance (bottom row, $v_p>0$) depends non-monotonically on speed and is poorest near $v_p=c_{g,p}$. Conditions: $P=4$ probes, $\sigma_m=0.01$ m, $\lvert v_p\rvert/c_{g,p}=0.5,\,1.0,\,2.0$. Shaded regions indicate standard deviation over $18$ runs.}
\label{fig:moving}
\end{figure}

The results in Figure~\ref{fig:moving} show a strongly speed-dependent, non-monotonic response. Probes moving against the waves ($v_p<0$) maintain performance close to the fixed-probe case, whereas co-moving probes at $v_p=0.5c_{g,p}$ and $c_{g,p}$ show substantially increased error. At $\varepsilon=0.10$, mean late-time NRMSE is $0.1272$ and $0.1695$, respectively. At $v_p=2c_{g,p}$, however, it is $0.0667$, so poorer performance cannot be attributed generically to co-motion or to a simple crest-encounter-frequency argument. The present tests therefore establish a velocity dependence but do not uniquely identify its mechanism.

\begin{figure}[htbp]
\centering
\includegraphics[width=0.920\linewidth]{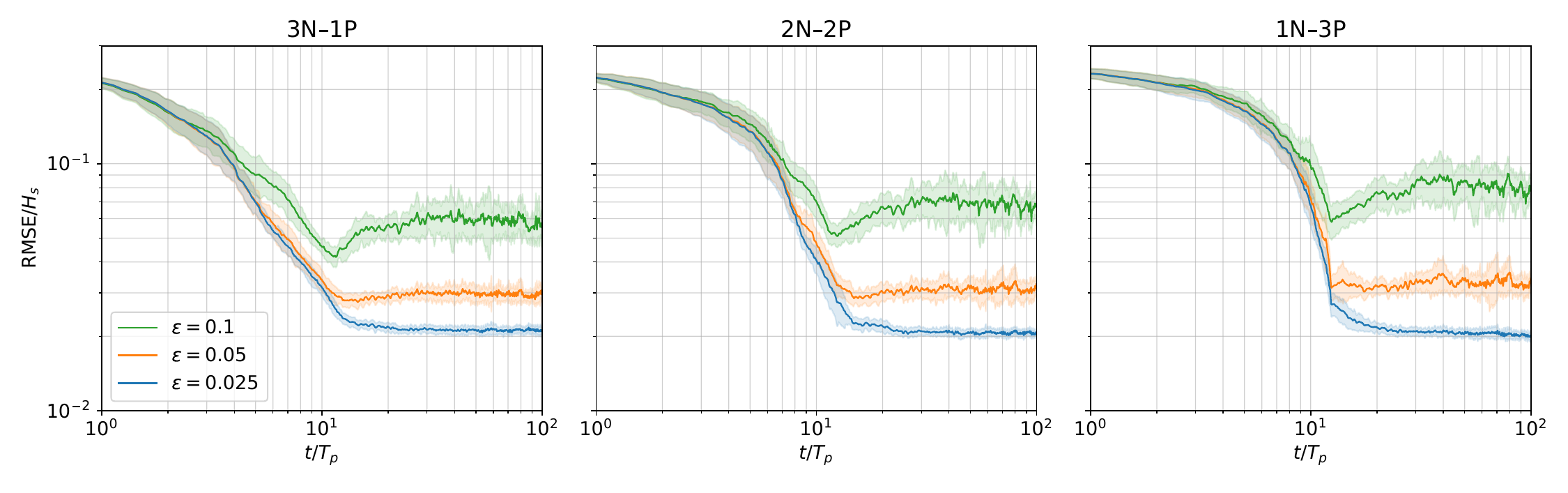}
\caption{Effect of mixed probe directions on reconstruction accuracy. Even one probe moving against the waves preserves reconstruction quality. Notation: $x$N-$x$P indicates probes moving in negative and positive directions. Conditions: $P=4$ probes, $\lvert v_p\rvert/c_{g,p}=1$, $\sigma_m=0.01$ m. Shaded regions indicate standard deviation over $18$ runs.}
\label{fig:np}
\end{figure}

To investigate further, we test mixed configurations where some probes move with and others against the waves. Figure~\ref{fig:np} shows results for configurations labeled $x$N-$x$P, with $x$ the number of probes moving in the negative (N) and positive (P) directions. For the tested speed $|v_p|=c_{g,p}$, even a single probe moving against the wave direction is sufficient to maintain meaningful reconstruction accuracy; we restrict this conclusion to the tested configuration rather than infer a general path-planning rule.

\subsubsection{Computational Performance}

Using $N=256$ grid points, $N_e=100$ ensemble members, $P=4$ probes, and $T_p/\Delta t_a=16$, the method achieves a computational speed of approximately $38.7\,T_p$ per second on an Intel Core i7-13700H with numerical libraries restricted to one thread, corresponding to $\sim309\times$ real time. The median wall time for an $800$ s reconstruction is $2.59$ s, with an observed range of $2.47$--$2.62$ s.

For each domain, timings cover all three steepness levels and realizations 0 and 1, with three repetitions per combination (18 timed calls per domain), after one full warm-up per combination. Calls are run sequentially in shuffled order; all measured repetitions are retained. The complete, unmodified solver call is timed, including initialization, additive inflation, diagnostics, and history storage, but excluding input loading, synthetic observation generation, external error evaluation, and file output. The benchmark uses Python 3.12.8, NumPy 2.4.6, and SciPy 1.17.1 on Windows 11, with single-threaded BLAS and FFT. Speeds are computed from the median wall time; these are hardware-specific throughput measurements, not worst-case latency guarantees.

\subsection{Open Boundary Domain}

We now apply the method in a separate open-boundary synthetic configuration with wave generation and absorption zones (Sec.~\ref{sec:open_boundary_test}).

\subsubsection{Setup Adjustments}

The open-boundary configuration uses $P=4$ uniformly spaced probes with measurement error $\sigma_m=0.05$ m, larger than the $\sigma_m=0.01$ m used in the periodic case. In these twin experiments, the same $\sigma_m$ is used both as the standard deviation of the injected observation noise and in the filter covariance $\mathbf{R}=\sigma_m^2\mathbf{I}$. Initial tests with $\sigma_m=0.01$ m produced large local perturbations at the upstream probe, where the pre-update ensemble spread and the observation anomaly between the measurement and the zero-mean ensemble are both large. Because the two domains therefore use different observation-noise levels in addition to different boundary treatments, their absolute NRMSE values are reported as results of separate configurations rather than as a controlled cross-domain performance comparison. The mechanism behind the different upstream behavior is the following.
\begin{itemize}
\item In the \textit{periodic} domain, every wave packet that passes a probe propagates around the loop and revisits the same probe after $\sim L/c_{g,p}=20\,T_p$. A noisy upstream update is therefore re-sampled and gradually corrected on each pass, so its long-term influence is bounded.
\item In the \textit{open} domain, by contrast, each wave packet enters from the generation zone, passes the upstream probe once, and propagates downstream into the absorption zone without ever returning. A noisy update at the upstream probe is advected forward through the entire reconstruction region before the filter has another opportunity to correct it.
\end{itemize}
Increasing $\sigma_m$ from $0.01$ m to $0.05$ m softens the gain matrix at the upstream probe, reducing the magnitude of these one-shot perturbations.

\begin{figure}[htbp]
\centering
\includegraphics[width=0.720\linewidth]{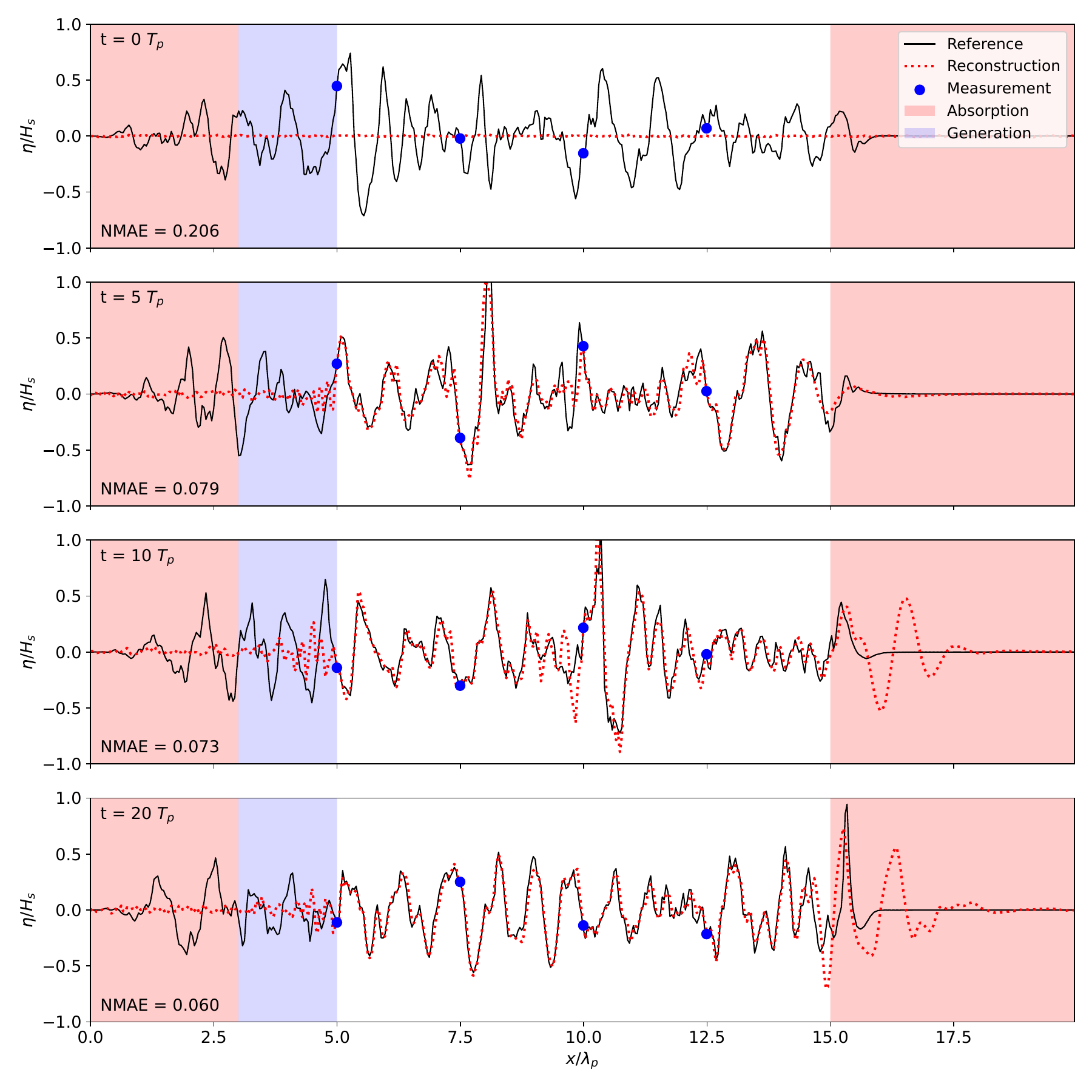}
\caption{Representative reconstruction in an open-boundary domain. Absorption (red) and generation (blue) zones are excluded from error calculations. Conditions: $\varepsilon=0.10$, $H_s^{\text{emp}}=3.12$ m, $P=4$ probes, $\sigma_m/H_s^{\text{emp}}=0.016$. Realization 2 is shown; the initial measurement markers are simulated for display and are not assimilated.}
\label{fig:aperiodic}
\end{figure}

After initial testing, the absorption damping was set to $d_a=0.05$ and the noise generation variance to $\sigma_g^2=(H_s/20)^2$. These open-boundary parameter choices were made using the development realizations only; evaluation realizations 2–19 were not used for parameter selection. A representative reconstruction is shown in Figure~\ref{fig:aperiodic}, where the absorption (red) and generation (blue) zones are visible at the domain boundaries.

\subsubsection{Effect of Wave Steepness}

\begin{figure}[htbp]
\centering
\includegraphics[width=0.720\linewidth]{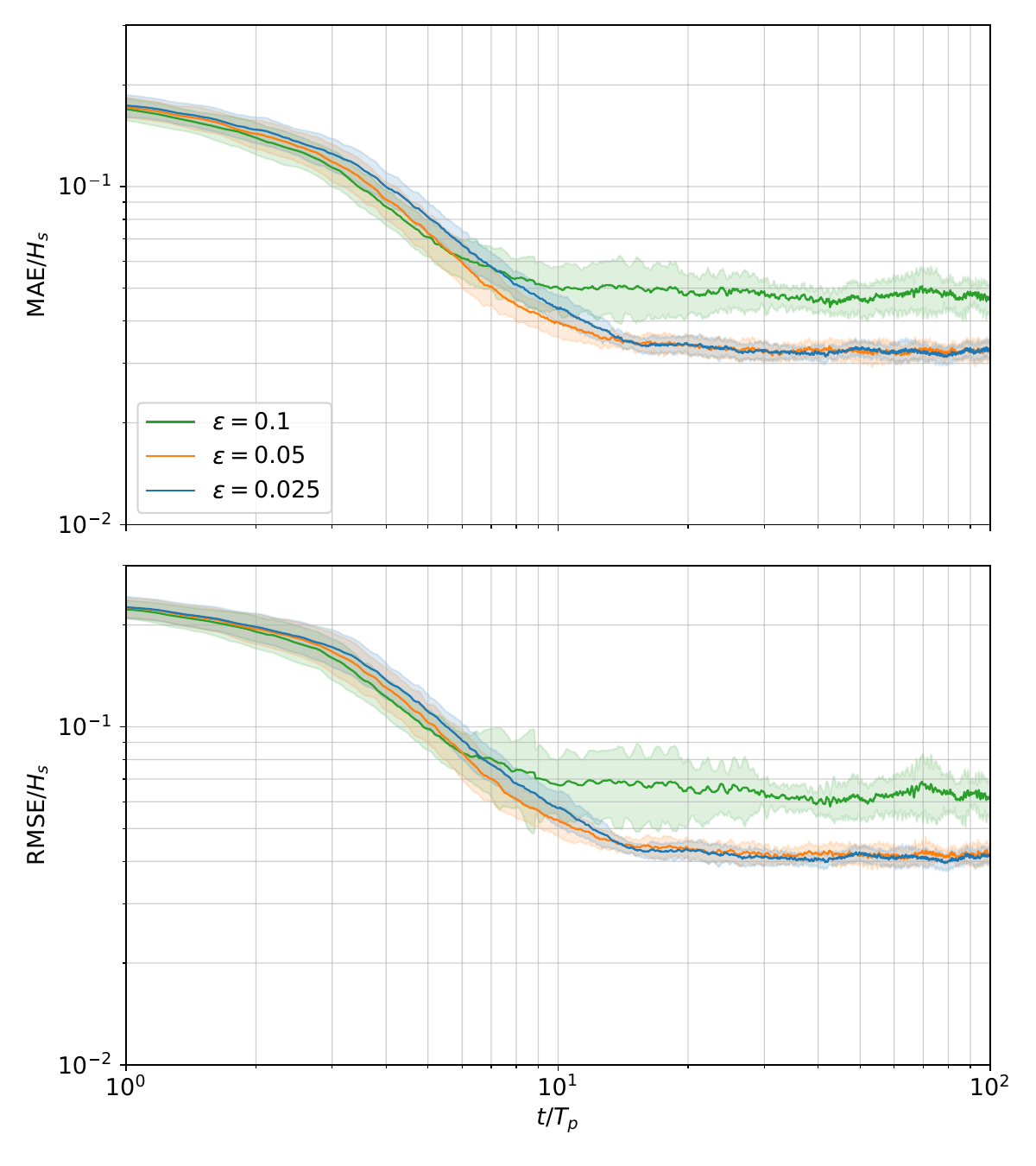}
\caption{Effect of wave steepness on reconstruction accuracy in the open-boundary domain. The error dip observed in the periodic case (Figure~\ref{fig:steepness}) is absent. Conditions: $P=4$ probes, $\sigma_m=0.05$ m. Shaded regions indicate standard deviation over $18$ runs.}
\label{fig:Aperiodic_steepness}
\end{figure}

Figure~\ref{fig:Aperiodic_steepness} shows the normalized MAE and RMSE over time for different wave-steepness values in the open-boundary domain. Three observations stand out.

Within the open-boundary configuration, the fixed $0.05$ m observation noise has the largest relative influence at low steepness, while reconstruction error increases with steepness once model mismatch becomes more important. We do not interpret the absolute open-versus-periodic error difference because the two configurations use different observation-noise levels and boundary treatments. The dip near $t/T_p=10.5$ observed in the periodic case is absent here, consistent with its being specific to the periodic configuration. For $t/T_p>50$ the error reaches a stable plateau with mean late-time NRMSE $0.0411$, $0.0419$, and $0.0640$ at $\varepsilon=0.025$, $0.05$, and $0.10$, respectively, demonstrating stable reconstruction in this non-repeating synthetic test.

\subsubsection{Spatial Error Distribution}

\begin{figure}[htbp]
\centering
\includegraphics[width=0.720\linewidth]{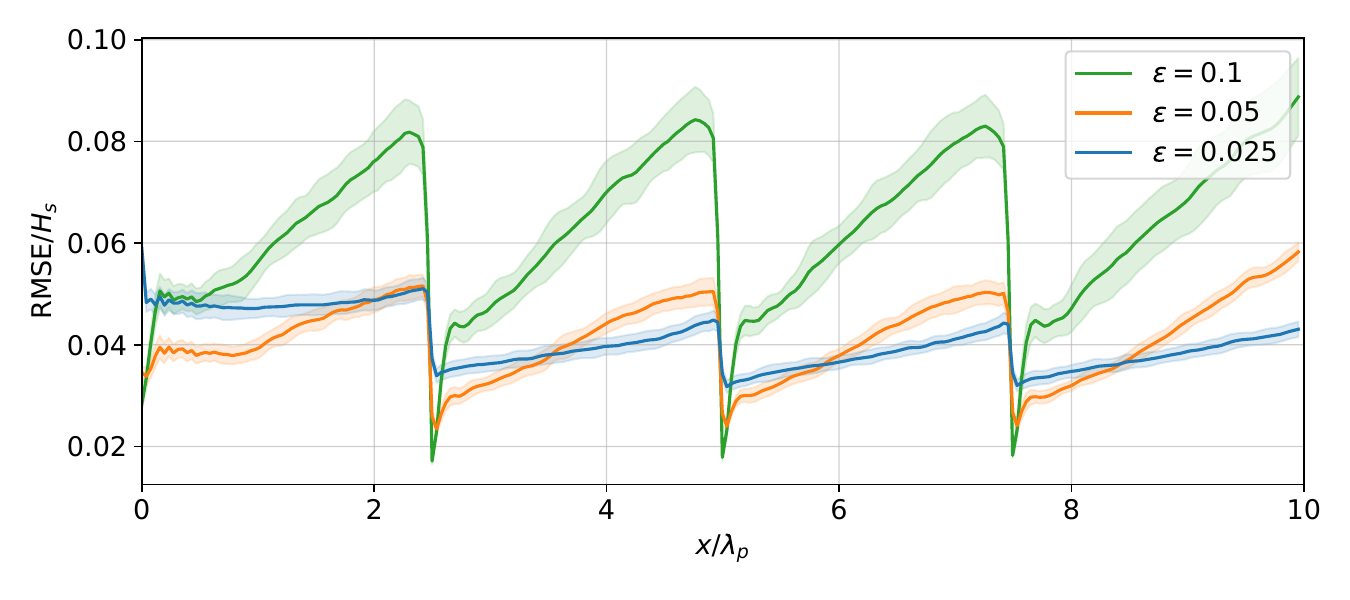}
\caption{Spatial distribution of NRMSE in the open-boundary domain, averaged over $t/T_p>50$. The error is lowest at probe locations and increases downstream. Conditions: $P=4$ probes, $\sigma_m=0.05$ m. Shaded regions indicate standard deviation over $18$ runs.}
\label{fig:profile}
\end{figure}

To understand how reconstruction accuracy varies across the domain, we compute the time-averaged spatial RMSE profile for $t/T_p>50$, after the error has stabilized. Figure~\ref{fig:profile} shows the resulting NRMSE as a function of position $x$ within the central reconstruction region (excluding absorption and generation zones). The error is lowest at the probe locations and increases in the downstream direction between probes, reflecting the accumulation of unresolved nonlinear interactions during propagation. This sawtooth pattern is most pronounced at high wave steepness, where nonlinear effects are strongest. For the lowest wave steepness ($\epsilon=0.025$), the minimum does not coincide exactly with the probe positions because $\sigma_m=0.05$ m corresponds to 6.25\% of $H_s=0.80$ m (approximately 25\% of the nominal surface-elevation standard deviation $H_s/4$), so the direct probe updates are relatively noisy.

\subsubsection{Computational Performance}

In the open-boundary setup, using $N=512$ grid points, $N_e=100$ ensemble members, $P=4$ probes, and $\Delta t_a=T_p/16$, the method runs at approximately $19.5\,T_p$ per second, or $\sim156\times$ real time. Under the same benchmark protocol and hardware, the median wall time for an $800$ s reconstruction is $5.13$ s, with an observed range of $4.97$--$5.93$ s. The reduction relative to the periodic case is consistent with the doubled grid size and the additional boundary-treatment work.

\subsection{Comparison to Literature}

Direct quantitative comparison across published wave-reconstruction studies is challenging because filter type, sensing modality, and target sea states differ significantly between works. Within these limits, our findings align consistently with prior results.

Classical Kalman filtering has been demonstrated for reconstruction from discrete wave-height sensors in numerical and experimental settings \cite{Chen2023AFields}, while explicit nonlinear data-assimilation schemes have also been studied with noisy surface-elevation measurements \cite{Yoon2016AnMethod}. These approaches motivate sequential assimilation but differ from the ensemble, reduced-order formulation considered here.

Variational, optimization, and adjoint methods coupled to Higher-Order Spectral (HOS) forward models \cite{Desmars2020ExperimentalGauges,Desmars2021ReconstructionMethod,Wu2022AnMethod,Desmars2023NonlinearWaves} retain richer nonlinear physics, generally at greater computational cost. Recent shipborne-radar work has also combined nonlinear HOS wave evolution with data assimilation for phase-resolved reconstruction and short-term prediction \cite{Yao2025RadarWave}. Because observation density, error metrics, forecast horizons, and hardware differ across studies, we do not make a direct quantitative accuracy or timing equivalence from published values.

EnKF--HOS has been tested with sparse point observations in synthetic cases as well as with real radar data \cite{Wang2021PhaseResolvedAssimilation}. Relative to the nonlinear HOS forecast employed by Wang and Pan, our LWT--CDR forecast deliberately uses a lower-fidelity model to reduce computational cost; differences in sensing configurations, error metrics, and computational setups preclude a direct numerical accuracy or speed comparison. Recent machine-learning approaches likewise include reconstruction from sparse remote-sensing measurements \cite{Ehlers2023MachineData}. The distinction of the present study is therefore not sparse sensing alone, but the use of a deliberately inexpensive LWT--CDR forecast with very few local probes, systematic probe/cadence/noise sensitivity tests, and explicit single-CPU timing benchmarks.

In summary, the observed increase of error with steepness is consistent with increasing reduced-order model mismatch, but the present experiments do not uniquely decompose that error among forecast-model, sensing, and filter contributions.

\subsection{Effect of the Corrected Dispersion Relation}

\begin{figure}[htbp]
\centering
\includegraphics[width=0.480\linewidth]{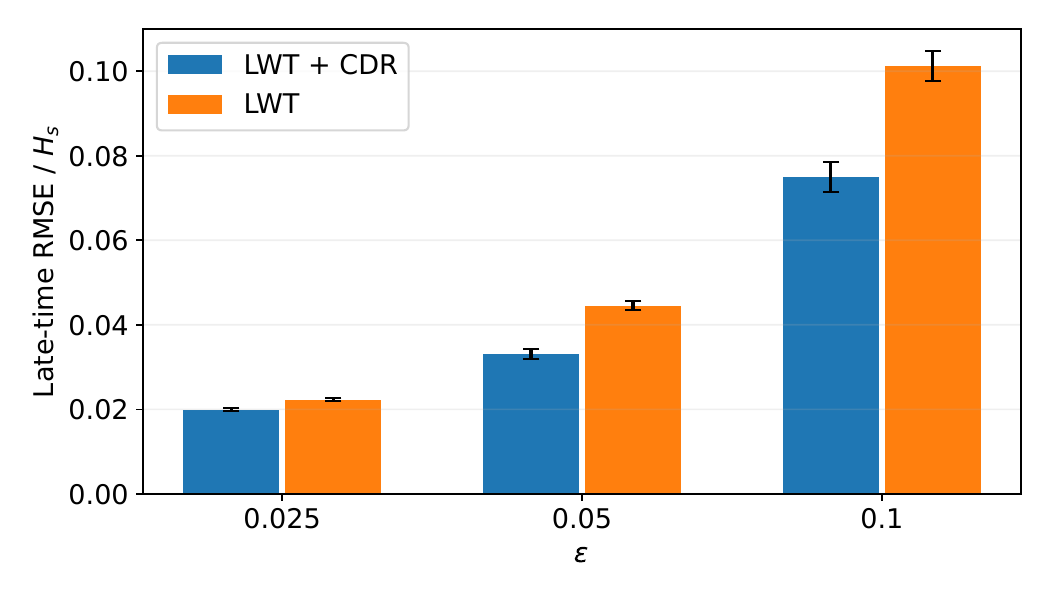}
\includegraphics[width=0.480\linewidth]{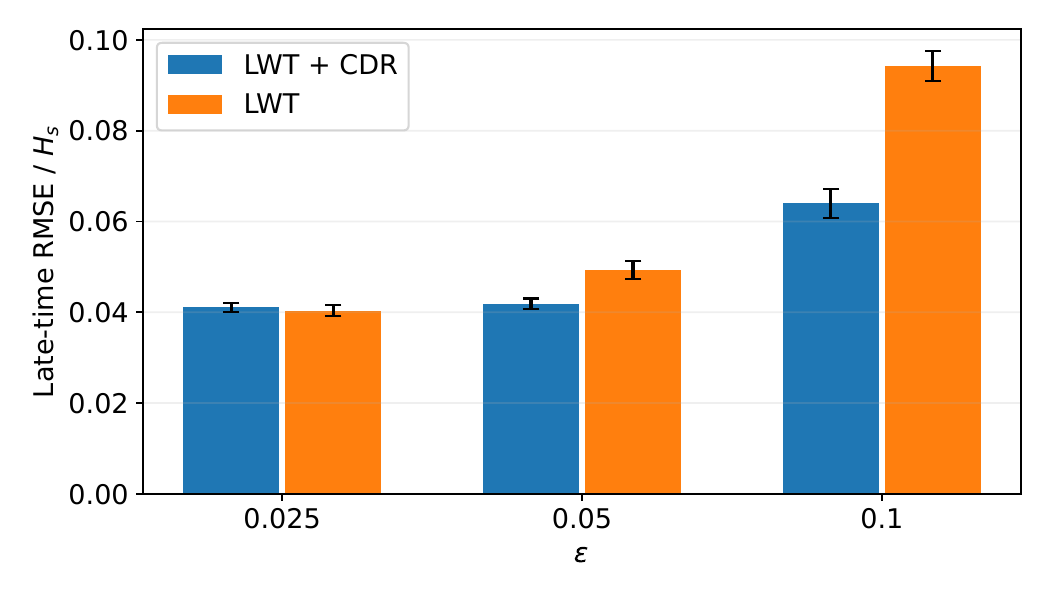}
\caption{Effect of CDR in the periodic domain (left) and open-boundary domain (right). Conditions: $P=4$ probes, with $\sigma_m=0.01$ m in the periodic domain and $\sigma_m=0.05$ m in the open-boundary domain. Bars show mean late-time NRMSE over $50<t/T_p\leq100$; error bars indicate one population standard deviation over 18 runs.}
\label{fig:cdr_comparison}
\end{figure}

Figure~\ref{fig:cdr_comparison} compares the reconstruction with and without CDR, using 18 evaluation realizations. At $\varepsilon=0.10$, removing CDR increases mean late-time NRMSE from $0.0750$ to $0.1012$ in the periodic domain and from $0.0640$ to $0.0943$ in the open domain. Relative to LWT alone, CDR therefore reduces error by $25.9\%$ and $32.1\%$, respectively. The benefit is smaller at low steepness; at $\varepsilon=0.025$ in the open domain, CDR slightly increases mean error from $0.0403$ to $0.0411$.

\subsection{Correlation and Spectral-Amplitude Error}

To complement the amplitude-sensitive RMSE, we evaluate the instantaneous spatial Pearson correlation $r(t)$ between the reconstructed surface $\widehat\eta_j(t)$ and the reference $\eta_j^*(t)$, together with a relative Fourier-amplitude error $E_A(t)$. At each analysis time, the correlation is
\begin{equation}
r(t)=\frac{\sum_j(\widehat\eta_j-\overline{\widehat\eta})(\eta_j^*-\overline{\eta^*})}{\sqrt{\sum_j(\widehat\eta_j-\overline{\widehat\eta})^2\sum_j(\eta_j^*-\overline{\eta^*})^2}}.
\end{equation}
For either surface $\eta$, the one-sided spectral amplitudes are
\begin{equation}
A_m[\eta]=\frac{c_m}{\sum_jw_j}\left|\sum_{j=0}^{N-1}w_j(\eta_j-\overline\eta_w)e^{-2\pi i mj/N}\right|,\quad
\overline\eta_w=\frac{\sum_jw_j\eta_j}{\sum_jw_j},
\end{equation}
where $m=1,\ldots,N/2$, $c_m=2$ except $c_{N/2}=1$, and the zero mode is excluded. The relative spectral-amplitude error is
\begin{equation}
E_A(t)=\frac{\left[\sum_m\left(A_m[\widehat\eta]-A_m[\eta^*]\right)^2\right]^{1/2}}{\left[\sum_mA_m[\eta^*]^2\right]^{1/2}}.
\end{equation}
The correlation tests phase-resolved spatial agreement, whereas $E_A$ isolates disagreement in modal amplitudes irrespective of phase. Both evaluations use $N=256$ grid points: the full periodic grid with $w_j=1$, or the central $10\lambda_p$ open-domain reconstruction region ($5\le x/\lambda_p<15$) with a Hann window $w_j=\tfrac12[1-\cos(2\pi j/(N-1))]$ to suppress boundary leakage.

\begin{table*}[t]
\caption{Late-time mean correlation and relative spectral-amplitude error, averaged over $50<t/T_p\le100$ and all 18 evaluation realizations.}
\label{tab:spectral_errors}
\centering
\small
\begin{tabular}{lrrrr}
\hline
\textbf{$\varepsilon$} & \textbf{Periodic $r$} & \textbf{Periodic $E_A$} & \textbf{Open $r$} & \textbf{Open $E_A$} \\
\hline
0.025 & 0.9968 & 0.0665 & 0.9861 & 0.1054 \\
0.050 & 0.9912 & 0.0925 & 0.9854 & 0.1015 \\
0.100 & 0.9544 & 0.1781 & 0.9662 & 0.1642 \\
\hline
\end{tabular}
\end{table*}

All cases achieve late-time spatial correlations greater than $0.95$. As steepness increases from $0.025$ to $0.10$, the spectral-amplitude error increases from $0.0665$ to $0.1781$ in the periodic domain and from $0.1054$ to $0.1642$ in the open domain. As with the RMSE results, the two domains have different observation-noise and boundary configurations and are not interpreted as a controlled cross-domain comparison.

\label{conclusion}

\section{Conclusion}

This work introduced and systematically evaluated in synthetic tests an Ensemble Kalman Filter framework coupled to Linear Wave Theory with a Corrected Dispersion Relation (EnKF-LWT-CDR) for phase-resolved reconstruction of ocean surface waves from sparse point measurements. By embedding a reduced-fidelity but computationally cheap forecast model within a stochastic ensemble assimilation cycle equipped with covariance localization, innovation-driven additive inflation, and spectral filtering, the method recovers full spatiotemporal wave fields from only $P\sim\mathcal{O}(1)$ sensors on grids of $N\sim\mathcal{O}(10^2-10^3)$ points.

\paragraph{Performance}

Across JONSWAP sea states with $T_p=8\,\mathrm{s}$ and steepness $\varepsilon\in[0.025,0.10]$, the method attains late-time normalized RMSE $0.0750\pm0.0035$ in the periodic domain and $0.0640\pm0.0032$ in the separate open-boundary configuration at the highest tested steepness ($\varepsilon=0.10$). The increase of reconstruction error with steepness is consistent with increasing reduced-order model mismatch, but is not uniquely attributable to the forecast model alone. On an Intel Core i7-13700H with single-threaded numerical libraries, the periodic-domain configuration runs at approximately $309\times$ real time, and the open-boundary configuration at approximately 156× real time, demonstrating computational throughput compatible with real-time implementation. These tests quantify reconstruction at assimilation times; they do not establish independent future forecast skill without further observations.

\paragraph{Design guidelines}

Systematic parameter studies yielded concrete guidelines for the tested periodic configuration: four probes per $10\lambda_p$ domain (one probe per $2.5\lambda_p$) provide a favorable accuracy-instrumentation trade-off; assimilation at $T_p/\Delta t_a=4$ remains stable but increases error relative to the baseline; and the method tolerates probe-spacing irregularity up to the tested $\sigma_{\Delta x}/\lambda_p=1.5$, with increased variability at high steepness. Probe-motion performance is non-monotonic in co-moving speed: the largest degradation occurs near $v_p=c_{g,p}$, while counter-wave probes remain close to fixed-probe performance; at the tested mixed-direction speed $|v_p|=c_{g,p}$, including one counter-propagating sensor maintains meaningful reconstruction accuracy. The separate open-boundary synthetic test demonstrates stable reconstruction under non-repeating conditions, but because its measurement-noise level and boundary treatment differ from the periodic case, it is not used as a controlled validation of every periodic sensitivity conclusion.

\paragraph{Future work}

Several extensions are warranted. First, generalization to three-dimensional, directional sea states is essential to quantify the cost of directional spreading and to design optimal probe layouts and trajectories for swarms of unmanned surface vehicles. Second, the assimilation cycle should be extended to include additional physics, namely ambient currents, wind input, and vessel-wave coupling, broadening applicability to operational scenarios. Related work in geophysical flows has demonstrated the combination of data-driven unresolved-scale models with data assimilation \cite{Pawar2021DataAssimilation}. Finally, hybrid frameworks that combine the present physics-based forecast with machine-learning corrections, targeting in particular the bound-wave components missed by the reduced-order model, are a promising route to reducing steepness-dependent reconstruction error while preserving the computational efficiency needed for potential onboard implementation.

\textbf{Data availability.} Data supporting the findings of this study are available from the corresponding author upon reasonable request.

\textbf{Declaration of generative AI and AI-assisted technologies in manuscript preparation}

During the preparation of this manuscript, the authors used ChatGPT and Claude primarily to assist with language editing, clarity, organization, and literature review. All scientific methods, equations, computational codes, analyses, results, and conclusions were developed or independently verified by the authors. The authors reviewed and edited all AI-assisted content and take full responsibility for the accuracy, originality, and integrity of the manuscript.

\bibliography{references}

\end{document}